\documentclass[11pt,twoside]{article}

\usepackage{authblk}

\usepackage{fullpage}

\usepackage{epsf}
\usepackage{fancyhdr}
\usepackage{graphics}
\usepackage{graphicx}
\usepackage{psfrag}

\usepackage[linesnumbered,ruled]{algorithm2e}
\DontPrintSemicolon

\usepackage{color}

\usepackage{amsthm}
\usepackage{amsfonts}
\usepackage{amsmath}
\usepackage{amssymb,bbm}
\usepackage{mathrsfs}

\usepackage{tikz-cd} 

\usepackage[colorlinks]{hyperref}

\usepackage{chngpage}
\usepackage{tabularx}%

\usepackage{enumitem}
\usepackage{booktabs}
\usepackage{caption,subcaption}

\usepackage{mathtools}

\usepackage{float}
\usepackage[normalem]{ulem}
\usetikzlibrary{arrows.meta,calc}
\definecolor{ink}{HTML}{253449}
\definecolor{blue}{HTML}{315CB5}
\definecolor{green}{HTML}{008C77}
\definecolor{amber}{HTML}{DB921E}
\definecolor{grid}{HTML}{B2C0CE}

\newcommand{\PT}[3]{
\Gamma^{#1}_{#3 \leftarrow #2}
}

\newcommand{\Rnum}[1]{\mathrm{\uppercase\expandafter{\romannumeral #1}}}
\newcommand{\Sec}{\mathrm{Sec}}

\newcommand{\isop}{\psi}

\newcommand{\tilv}{\tilde{v}}

\newcommand{\tilJ}{\widetilde{J}}
\newcommand{\tilR}{\widetilde{R}}

\newcommand{\tilPhi}{\widetilde{\Phi}}

\newcommand{\tilxi}{\tilde{\xi}}
\newcommand{\tilI}{\widetilde{{I}}}

\newcommand{\tilproposal}{\widetilde{\proposal}}
\newcommand{\tiltransition}{\widetilde{\transition}}

\newcommand{\barU}{\bar{U}}
\newcommand{\barV}{\bar{V}}
\newcommand{\barW}{\bar{W}}
\newcommand{\barY}{\bar{Y}}
\newcommand{\supp}{\mathrm{supp}}

\newcommand{\proposal}{\mathcal{P}}
\newcommand{\transition}{\mathcal{T}}

\newcommand{\gradf}{\nabla f}

\newcommand{\Ksec}{K_{\mathrm{sec}}}

\newcommand{\frakXM}{\mathfrak{X}(\cM)}

\newcommand{\cB}{\mathcal{B}}

\newcommand{\cZ}{\mathcal{Z}}

\newcommand{\defn}{:=}

\theoremstyle{plain}

\newtheorem{theorem}{Theorem}

\newtheorem{lemma}{Lemma}
\newtheorem{corollary}{Corollary}

\newtheorem{assumption}{Assumption}
\newtheorem{fact}{Fact}

\newlength{\widebarargwidth}
\newlength{\widebarargheight}
\newlength{\widebarargdepth}

\makeatletter
\long\def\@makecaption#1#2{
        \vskip 0.8ex
        \setbox\@tempboxa\hbox{\small {\bf #1:} #2}
        \parindent 1.5em  
        \dimen0=\hsize
        \advance\dimen0 by -3em
        \ifdim \wd\@tempboxa >\dimen0
                \hbox to \hsize{
                        \parindent 0em
                        \hfil
                        \parbox{\dimen0}{\def\baselinestretch{0.96}\small
                                {\bf #1.} #2
                                }
                        \hfil}
        \else \hbox to \hsize{\hfil \box\@tempboxa \hfil}
        \fi
        }
\makeatother

\long\def\comment#1{}
\definecolor{battleshipgrey}{rgb}{0.52, 0.52, 0.51}
\definecolor{darkgray}{rgb}{0.66, 0.66, 0.66}
\definecolor{darkgreen}{rgb}{0.0, 0.2, 0.13}
\definecolor{darkspringgreen}{rgb}{0.09, 0.45, 0.27}
\definecolor{dukeblue}{rgb}{0.0, 0.0, 0.61}
\definecolor{olivedrab7}{rgb}{0.24, 0.2, 0.12}
\definecolor{darkblue}{rgb}{0.0, 0.0, 0.55}
\definecolor{darkscarlet}{rgb}{0.34, 0.01, 0.1}
\definecolor{candyapplered}{rgb}{1.0, 0.03, 0.0}
\definecolor{ao(english)}{rgb}{0.0, 0.5, 0.0}
\definecolor{applegreen}{rgb}{0.55, 0.71, 0.0}

\makeatletter
\def\moverlay{\mathpalette\mov@rlay}
\def\mov@rlay#1#2{\leavevmode\vtop{%
   \baselineskip\z@skip \lineskiplimit-\maxdimen
   \ialign{\hfil$\m@th#1##$\hfil\cr#2\crcr}}}
\newcommand{\charfusion}[3][\mathord]{
    #1{\ifx#1\mathop\vphantom{#2}\fi
        \mathpalette\mov@rlay{#2\cr#3}
      }
    \ifx#1\mathop\expandafter\displaylimits\fi}
\makeatother

\DeclareMathOperator{\trace}{trace}

\DeclareMathOperator{\vol}{vol}

\newcommand{\real}{\ensuremath{\mathbb{R}}}

\newcommand{\Ind}{\ensuremath{\mathbb{I}}}

\newcommand{\Exs}{\ensuremath{{\mathbb{E}}}}
\newcommand{\Prob}{\ensuremath{{\mathbb{P}}}}

\newcommand{\Normal}{\ensuremath{\mathcal{N}}}
\newcommand{\cM}{\ensuremath{\mathcal{M}}}
\newcommand{\cT}{\ensuremath{\mathcal{T}}}

\newcommand{\Ric}{\mathrm{Ric}}
\newcommand{\Hess}{\mathrm{Hess}_g}
\newcommand{\Proj}{\mathrm{Proj}}
\newcommand{\eigenmin}{\lambda_{\min}}
\newcommand{\eigenmax}{\lambda_{\max}}
\newcommand{\St}{\mathrm{St}} 
\newcommand{\Sym}{\mathrm{Sym}}

\newcommand{\diverge}{\mathrm{div}}
\DeclarePairedDelimiterX{\infdivx}[2]{(}{)}{%
  #1\;\delimsize\|\;#2%
}

\newcommand{\tvdist}[2]{\ensuremath{ d_{\mathrm{{TV}}}\parenth{#1, #2} }}

\newcommand{\Ot}{\widetilde{O}}

\newcommand{\brackets}[1]{\left[ #1 \right]}
\newcommand{\parenth}[1]{\left( #1 \right)}

\newcommand{\braces}[1]{\left\{ #1 \right \}}
\newcommand{\abss}[1]{\left| #1 \right |}
\newcommand{\angles}[1]{\left\langle #1 \right \rangle}

\newcommand{\tp}{^\top}

\newcommand{\vecnorm}[2]{\left\| #1\right\|_{#2}}
\newcommand{\enorm}[1]{\vecnorm{#1}{2}}

\newcommand{\vecnormop}[1]{\vecnorm{#1}{\mathrm{op}}}
\newcommand{\vecnormF}[1]{\vecnorm{#1}{\mathrm{F}}}

\title{Mixing  of Geodesic Walk Metropolis on Riemannian Manifolds}
\author{Minhui Jiang}
\affil{ETH Z\"urich}

\begin{document}

\maketitle
\begin{abstract}
We study sampling from a probability distribution defined on a Riemannian manifold. Geodesic walk Metropolis, which automatically adapt its proposals based on the local geometry of the manifold, is a natural generalization of random walk Metropolis (RWM) on Euclidean space to Riemannian manifolds. We provide a lower bound on the conductance of the geodesic walk Metropolis, and thus a mixing time upper bound in total variation distance under a warm start. 

Our assumptions require the Riemannian manifold to be complete, its curvature tensor $R$ to satisfy $\vecnormop{R}\leq K$ and $\vecnormop{\nabla R}\leq G$, the negative log-density $f$ to be $L$-smooth and the distribution satisfies isoperimetric inequality with constant $\psi$. Specially, we show a mixing time of $\Ot(1+{n}{\psi^{-2}}\max\braces{K,G^{2/3},L})$ for the geodesic walk Metropolis under a warm start. 
In particular, we do not impose sign conditions on the sectional curvatures of the Riemannian manifold, nor do we require the distribution to be log-concave or compactly supported. 

As applications, we first recover the tight mixing time $\Ot(n\kappa)$ of RWM for log-concave distributions defined on $\mathbb{R}^n$ with condition number $\kappa$. Then, for uniform distributions on manifolds with sectional curvatures lower bounded by $k>0$, we show a dimension-free mixing time of $\Ot(k^{-1}{\max\braces{K,G^{2/3}}})$. Finally, we apply our result to Bingham-von Mises-Fisher distributions supported on spheres and Stiefel manifolds to show quantitative mixing time upper bounds when the Bakry-\'Emery curvature-dimension condition is satisfied.
\end{abstract}


\section{Introduction}
Sampling from probability distributions defined on Riemannian manifolds is an important challenge in many fields, such as statistics, diffusion modelling and molecular design. In Bayesian statistics, sampling from the posterior distribution is essential for estimation and uncertainty quantification.  In directional statistics, the data is often distributed on manifolds including circles and spheres, with applications in geology \cite{peel_fitting_2001,krajnovich_uncertainty_2020,rose_bayesian_2022} and atmospheric modelling \cite{jona-lasinio_spatial_2012,lang_circular_2020,murphy_joint_2025}. 

In diffusion-based generative modeling, sampling from a learned probability distribution is essential for generating new data. Riemannian diffusion models incorporate geometric constraints of the data by defining forward noising and reverse-time sampling processes directly on a manifold \cite{bortoli_riemannian_2022,huang_riemannian_2022}. In molecular docking, the combination of translations, rotations, and torsion angles yields the product manifold $\mathbb{R}^3\times \mathrm{SO}(3)\times\mathbb{T}^m$, on which diffusion models sample candidate binding poses \cite{jing_torsional_2022,corso2023diffdock}. Similarly, representing protein residues by rigid-body frames in $\mathrm{SE}(3)$ provides a geometric framework for diffusion-based generation of protein backbones \cite{pmlr-v202-yim23a,watson_novo_2023}.

To sample from a probability distribution on a Riemannian manifold, one natural algorithm is the geodesic walk Metropolis. It is a natural generalization of the random walk Metropolis (RWM) on Euclidean spaces to Riemannian manifolds.  In this paper, we analyze the conductance and mixing time of  geodesic walk Metropolis defined on Riemannian manifolds, and thus a mixing time upper bound in total variation (TV) distance under warm starts. 

Though geodesic walk Metropolis defined on Riemannian manifolds is similar to RWM in Euclidean spaces, three key differences remain. First, at point $x\in\cM$ we draw a velocity from multivariate normal distribution $\Normal\parenth{0,\frac{r^2}{n}\Ind_n}$ in the tangent space $T_x\cM$ instead of a global linear space $\real^n$. In this way, the algorithm draw proposals adapted to the local geometry of the manifold. Second, after picking the velocity, we follow the geodesic on $\cM$ by calling the exponential map $\exp_x(v)$, unlike following straight lines in $\real^n$. Finally, when computing the acceptance rate $\alpha(x,z)\defn \min\braces{1,\frac{e^{-f(z)}}{e^{-f(x)}}}$, the function $f$ is with respect to the volume form on the Riemannian manifold, rather than the Lebesgue measure in Euclidean space.

In this paper, we focus on geodesic walk Metropolis to sample from a general distribution $d\pi\propto e^{-f}d\vol_g$ defined on the manifold $(\cM,g)$. This is an extension of geodesic walk in \cite{mangoubi_rapid_2018,goyal2019sampling} to non-uniform distributions, and is also an extension of RWM  \cite{dwivedi_log-concave_2019,chen_fast_2020,andrieu_explicit_2024} to Riemannian manifolds.
In our framework, each attempted move uses values of $f$ and requires a standard multivariate Gaussian draw and an exponential-map evaluation. Our bounds counts iterations and assumes exact geodesic calculation.

Apart from these generalization perspectives, there are also practical reasons to study geodesic walk Metropolis. First, geodesic walk Metropolis only uses values of $f$, thus can be applied to applications where gradients of $f$ are unavailable or expensive to compute. Such examples include Bayesian inverse problems \cite{pavliotis_derivative-free_2022,grumitt_sequential_2024} and Bayesian optimization \cite{kandasamy_query_2017,Marko_approximate_Bayesian_2024}.
Second, for many manifolds in applications, the geodesics can be solved analytically, examples including spheres $S^{n-1}$, hyperbolic space $H^{n}$, Stiefel manifolds $\St(n,p)$, positive semidefinite matrices with the affine-invariant metric. In this scenario, geodesic walk Metropolis is directly implementable. In contrast, the Hamiltonian equation involving the logdensity $f$ often cannot be solved analytically and requires numerical integrators. Third, the analyzing of geodesic walk Metropolis is a buildstone for more complex algorithms like RHMC. Especially, geodesic integrators \cite{byrne_geodesic_2013,holbrook_geodesic_2018} are used to approximate the Hamiltonian trajectory, where following the geodesic flow is a subroutine inside the approximation.

In the rest of the introduction, we first introduce necessary notions on Riemannian manifold as well as Markov chains. Then we introduce the algorithm of geodesic walk Metropolis. Finally, we provide a summary of our contributions as well as a roadmap for the whole paper.

\paragraph{Riemannian Manifold Notions}
We let $(\cM,g)$ denote a complete Riemannian manifold without boundary, with $n$ as its dimension and $g$ as its Riemann metric tensor. Moreover, $\angles{\cdot,\cdot}_x$ denotes $g$ at the tangent space $T_x\cM$, and the subscript $x$ is omitted if it is clear from the context. For any $v\in T_x\cM$, we let $\vecnorm{v}x\defn \sqrt{\angles{v,v}_x}$.

Under chosen local coordinates $x=(x_1,\ldots,x_n)$, $g_x$ can be represented by a $n\times n$ matrix $g(x)$ given by
\begin{equation}\label{eq:g_as_matrix}
    g(x)_{ij}\defn \angles{{\partial}_i|_x,
    {\partial_j}|_x}_x,
\end{equation}
where we denote $\partial_i\defn \frac{\partial}{\partial x_i},\partial_j\defn\frac{\partial}{\partial x_j}$. We use $\pi$ to denote the target probability measure on $\cM$, and $\pi$ is assumed to admit a density function with respect to the volume form $d\vol_g$. See \cite[Proposition 2.41]{lee_introduction_2018} for the definition of volume forms.   
\begin{equation}\label{eq:target}
    \pi(d x)=\cZ^{-1}e^{-f(x)}\,d\vol_g(x),\text{ with }   0<\cZ\defn\int_{\cM}e^{-f(x)}\,d\vol_g(x)<\infty.
\end{equation}
Under a chosen local coordinate $(x_1,\ldots,x_n)$, $d\vol_g(x)=\det g(x)^{\frac12} dx_1 dx_2\ldots dx_n$ with $g(x)$ in Eq.~\eqref{eq:g_as_matrix}. We use $\exp_x:T_x\cM\to \cM$ to denotes exponential map (see \cite[Chapter~5]{lee_introduction_2018}).  By Hopf-Rinow theorem, on a complete Riemannian manifold, the exponential map $\exp_x$ is defined for the whole tangent space $T_x\cM$.

In this paper,  $\nabla$ denotes the Levi-Civita connection on $(\cM,g)$, which is metric-compatible and torsion-free.  That is,
for vector fields $X,Y,Z$ on $\cM$, 
\begin{equation}\label{eq:Levi_Civita_property}
\begin{aligned}
    &X\angles{Y,Z}=\angles{\nabla_XY,Z}+\angles{Y,\nabla_XZ},\\
    &\nabla_XY-\nabla_YX-[X,Y]=0.
\end{aligned}
\end{equation}

For a differentiable function $f:\cM\to\real$,  its Riemannian gradient at $x$ is
the vector $\nabla f(x)\in T_x\cM$ determined by
\begin{equation*}
    df_x(u)=\angles{\nabla f(x),u}_x,
    \qquad u\in T_x\cM.
\end{equation*}

We use $\frakXM$ to denote the smooth vector fields  on $\cM$. On manifold $(\cM,g)$, the Riemann curvature tensor $R:\mathfrak{X}(\cM)^3\to \mathfrak{X}(\cM)$ is given by
\begin{equation}\label{eq:appendix_curvature_convention}
    R(X,Y)Z
    \defn
    \nabla_X\nabla_YZ-\nabla_Y\nabla_XZ-\nabla_{[X,Y]}Z.
\end{equation}
The total covariant derivative  of  $R$  is a multilinear map $\nabla R:\mathfrak{X}(\cM)^4\to \mathfrak{X}(\cM)$ given by 
\begin{equation}\label{eq:cov_deri_R}
\begin{aligned}
 (\nabla R) (X,Y,Z,W)&= \nabla_W \parenth{R(X,Y)Z}-R(\nabla_W X,Y,Z)\\ 
 &\quad -R(X,\nabla_W Y,Z)-R(X,Y,\nabla_W Z). 
\end{aligned}
\end{equation}
The reader can check \cite[Proposition 4.17]{lee_introduction_2018} for the definition of total covariant derivatives of general tensor fields. 

Because $R$ and $\nabla R$ are $C^\infty(\cM)$-linear in each of its parameters, thus both are tensor fields by \textit{the tensor criterion}, see \cite[Proposition 21.11]{tu_differential_2017}. This means that when evaluated at fixed $x$, $X,Y,Z,W$ can only influence the value of $R$ or $\nabla R$ via their values at $x$. So for fixed $x\in\cM$, we also view $(\nabla R)_x$ as a multilinear map on $T_x\cM$. The tensor norms in Assumption~\ref{assump:manifold_regularity} are
pointwise intrinsic norms.  Explicitly,
\begin{equation}\label{eq:R_op_norm_def}
\begin{aligned}
    \vecnorm{R}{x,\text{op}}
    &\defn
    \sup_{\vecnorm{u_i}{}=1}
      \vecnorm{R_x(u_1,u_2)u_3}x,\\
    \vecnorm{\nabla R}{x,\text{op}}
    &\defn
    \sup_{\vecnorm{u_i}{}=1}
      \vecnorm{(\nabla R)_x(u_1,u_2,u_3,u_4)}x.
\end{aligned}
\end{equation}

For fixed  $x\in \cM$, let $\braces{v_i}_{i=1}^n$ be an orthonormal basis of $T_x\cM$. Let $E_x:\real^n\to T_x\cM$ be the linear map given by $E_x(\tilv)=\sum_{i=1}^n \tilv^i v_i$ for any $\tilv=(\tilv^i)_{i=1}^n\in\real^n$. Thus  the multivariate normal distribution $\Normal(0,\frac{r^2}{n}\Ind_n)$ on $T_x\cM$ is identified with the pushforward of the multivaraite normal $\Normal(0,\frac{r^2}{n}\Ind_n)$ on $\real^n$ under the map $E_x$. It is easy to verify that this distribution is well-defined (i.e., independent of the choice of orthogonal basis). \footnote{Under arbitrary chosen coordinates $x=(x_1,\ldots,x_n)$, the distribution is the pushforward of multivariate normal $\Normal(0,\frac{r^2}{n}g(x)^{-1})$ on $\real^n$ under the identity map $\tilv\mapsto \sum_{i=1}^n \tilv^i\partial_i$, with $g(x)$ defined in Eq.\eqref{eq:g_as_matrix}.}

\paragraph{Markov Chain Notations}
Let $(\Omega,d)$ be a separable metric space, and $\mathcal{B}$ denotes its Borel $\sigma$-algebra. A Markov chain on $\Omega$ is characterized by a \textit{transition kernel} $\cT$, which is a function $\cT:\Omega\times \mathcal{B}\to \real^+$ satisfying
\begin{itemize}
    \item For each $x\in \Omega$, $\cT(x,\cdot)$ is a probability measure over $(\Omega,\mathcal{B})$.
    \item For each $B\in\mathcal{B}$, $\cT(\cdot,B)$ is a $\mathcal{B}$-measurable function over $\Omega$. 
\end{itemize}
In this paper, we write $\cT_x(B)\defn \cT(x,B)$ and use $\cT_x$ to denote the transition measure at $x$.  

For a probability measure $\mu_0$ and a transition kernel $\transition$,  we define  $\mu_0\cT$ by
\begin{equation*}
(\mu_0\cT) (B)\defn \int_{\Omega}\cT_x(B) \mu_0(dx).
\end{equation*}
$\mu_0\transition$ is a probability measure, and applying $\transition$ recursively on $\mu_0$ gives us the measure after $k$ steps of Markov chain. We denote $\mu_k\defn \mu_0\transition^k$ for short. $\pi$ is called a \textit{stationary distribution} of $\transition$ if $\pi\transition = \pi$.

Given probability measures $\pi$ and $\mu$ over $\Omega$, the \textit{total variation distance}, or TV-distance for short, between them is defined as:
\begin{equation*}
\tvdist{\pi}{\mu}\defn \underset{B\in \cB}\sup \abss{\mu(B)-\pi(B)}.
\end{equation*}
We say an initial distribution $\mu_0$ is $M$-\textit{warm} with respect to stationary distribution $\pi$ if $\mu_0(B)\leq M\pi(B)$ for every Borel subset $B\subseteq \Omega$.

\paragraph{Introducing the Algorithm} The pseudo-code of geodesic walk Metropolis to sample from the  the target distribution in Eq.~\eqref{eq:target} is summarized in  Algorithm~\ref{algo_geodesic_walk}. 

\begin{algorithm}[H]\label{algo_geodesic_walk}
\caption{Geodesic Walk Metropolis  on Manifold $\cM$}
\SetKwComment{Comment}{//}{}
\KwIn{Oracle $f$, start $x^{(0)}\in \cM$, number of iterations $N$, step-size $r$}
\For{$\ell=1,\ldots, N$}{
     $x^{(\ell)}\defn x^{(\ell-1)}$\\    
      draw $U\sim \text{Unif}[0,1]$ \Comment{lazification step}
      \If{$U<\frac12$ }{
        draw $v\sim \Normal(0,\frac{r^2}{n}\Ind_n)$\\
        compute $z=\exp_{x^{(\ell-1)}}(v)$\\
        $x^{(\ell)}\defn z$ with probability $\min\braces{1,\frac{e^{-f(z)}}{e^{-f(x^{(\ell-1)})}}}$\\
      }
}
\Return{$x^{(N)}$}
\end{algorithm}

Fix $x\in\cM$, we use $\proposal_x$ and $\transition_x$ to denote the proposal distribution and transition distribution on $\cM$ in Algorithm \ref{algo_geodesic_walk} respectively.  We note that $\proposal_x$ is the pushforward of $\Normal(0,\frac{r^2}{n}\Ind_n)$ (as a distribution on $T_x\cM$) under the exponential map $\exp_x$, 
\begin{equation}\label{eq:proposal}
\proposal_x\defn \parenth{\exp_x}_{\#}\Normal(0,\frac{r^2}{n}\Ind_n). 
\end{equation}
We further set $\alpha(x,z):=\min\{1,{e^{-f(z)+f(x)}}\}$ and  $\alpha(x):=\int_{\cM}\alpha(x,z)\,\proposal_x(d z)$. The transition distribution of the geodesic walk Metropolis is
\begin{equation}\label{eq:transition_def}
  \transition_x(d z)
  =\alpha(x,z)\,\proposal_x(d z)
   +\parenth{1-\alpha(x)}\delta_x(d z),
\end{equation}
where $\delta_x$ denotes the dirac measure at $x$. We point out that the proposal and transition measures in Algorithm \ref{algo_geodesic_walk} actually correspond to their lazified version
\begin{equation*}
\tilproposal_x \defn \frac12 \proposal_x+ \frac12 \delta_x, \quad
\tiltransition_x\defn \frac12 \transition_x+ \frac12 \delta_x. 
\end{equation*}
In the paper however, we bound the conductance of the unlazified transition kernel $\cT_x$, because lazification makes the bound worse only by a constant factor $2$. 

We emphasize that geodesic walk Metropolis is reversible with respect to the distribution in Eq.\eqref{eq:target}. This holds because Liouville measure on a manifold is preserved under geodesic flow, see for example Theorem 1 in \cite{mangoubi_rapid_2018} for uniform distributins on manifolds ($f\equiv 0$), and Section 3 in \cite{goyal_sampling_2019} also provides a proof for compact manifolds specifically. For completeness, we provide a short proof for general distributions in Appendix~\ref{appendix:stationary}.

\paragraph{Our Contribution}
In this paper, we analyze the mixing time of geodesic walk Metropolis on Riemannian manifolds. The main result is an upper bound of mixing time in TV-distance under warm start summarized in Theorem \ref{th:mixing_under_warm}. We show the power of Theorem \ref{th:mixing_under_warm} by applying it to specific distributions on manifolds.  Corollary \ref{cor:Euclidean_space} is for log-concave distributions on Euclidean space, which recovers the tight mixing time in Euclidean space in \cite{andrieu_explicit_2024}. Corollary \ref{cor:uniform_positively_manifolds} and Corollary \ref{cor:uniform_sphere}
apply to uniform distributions on manifolds with sectional curvatures $\Sec\succeq k>0$, which provides a complementary result to \cite{mangoubi_rapid_2018} of mixing in Wasserstein distance.  Corollary \ref{cor:bingham_sphere} and Corollary \ref{cor:bingham_Stiefel} apply to Bingham-von Mises-Fisher distributions on spheres and Stiefel manifolds respectively, showing state-of-the-art mixing time when a curvature-dimension condition is satisfied. 

From the proof perspective, we provide a lower bound for the conductance of the transition kernel $\cT$. One important technical contribution is that we bound the TV-distance between two proposal distributions $\proposal_x$ and $\proposal_y$ for close $x,y$ on manifold $(\cM,g)$, which is summarized as Lemma \ref{lem:TV_proposal}. In Euclidean space one can compare translated Gaussians directly. On a manifold we compare expectations of bounded test functions under the two endpoint distributions, avoiding a global inverse of the exponential map.  

\paragraph{Roadmap}
The rest of the paper is organized as follows. Section \ref{sec:related_works} reviews related literature on Markov chain Monte Carlo for distributions defined on Riemannian manifolds. Section \ref{sec:assumptions_and_results} states our main result as well as underlying assumptions. Section~\ref{sec:examples_manifolds} applies our result to specific probability distributions of theoretical interest and of practical use in Bayesian statistics. Section~\ref{sec:proof_framework} introduces the important lemmas and the proof framework for our result. Section~\ref{sec:TV-proposal} proves the main technical contribution that bounds the TV-distance between two proposal distributions defined on the manifold.

\section{Related Works}\label{sec:related_works}

To sample from distributions defined on a high-dimensional Riemannian manifold, Markov chain Monte Carlo (MCMC) algorithms are the most popular.  Similar to sampling from distributions on Euclidean spaces, one popular class of MCMC algorithms is to discretize a stochastic differential equation on $(\cM,g)$ that has the correct stationary distribution, examples including overdamped Langevin dynamics and underdamped Langevin dynamics on manifolds. 

As an example of this discretization approach, \cite{girolami_riemann_2011} proposed Metropolis adjusted Langevin algorithm (MALA) and Hamiltonian Monte Carlo adapted to Riemmanian manifolds (RHMC). MALA on Riemannian manifolds discretizes overdamped Langevin dynamics \cite{girolami_riemann_2011}, and RHMC can be viewed as Lie–Trotter splitting for discretizing underdamped Langevin dynamics, see \cite{abdulle_long_2015}. 

Meanwhile, progress was made in theoretical understandings of RHMC and other MCMC algorithms on manifolds. \cite{gatmiry_convergence_2022} studied the mixing of Riemannian Langevin algorithm under log-Sobolev inequality. \cite{Bharath_Sampling_estimation_2025}  studied Langevin diffusion on compact manifolds. \cite{whalley_randomized_2024} established invariance and ergodicity of randomized time RHMC for compact manifolds.  \cite{eberle_space-time_2024} proved a space-time Poincar\'e inequality and bounded the $L^2$-relaxation time of randomized time RHMC via hypocoercivity. \cite{durmus_geodesic_2026} proposed geodesic slice sampling on Riemannian manifolds and proved its ergodicity and asymptotic convergence in TV-distance. 

Scholars also studied MCMC algorithms for specific distributions on certain manifolds. For uniform sampling on polytopes, \cite{lee_geodesic_2017} bounded the mixing time for geodesic walk Metropolis on polytopes. \cite{lee_RHMC_2018,kook_sampling_2022,gatmiry_sampling_2024} gave mixing time guarantees of RHMC on polytopes with  various metric tensors. \cite{Habeck_geodesic_slice_sphere_2025} studied the properties of geodesic slice sampling distributions on spheres. \cite{li_riemannian_2023} studied Riemannian Langevin algorithms on the products of spheres, and bounded mixing time under log-sobolev inequality. 

Meanwhile, various numerical integrators were proposed  for the implementation of RHMC. For example, \cite{byrne_geodesic_2013} constructed a geodesic integrator, \cite{cobb2019introducing} introduced an explicit symplectic integration scheme, \cite{lelievre_hybrid_2019} analyized the reversibility a velocity-Verlet integrator for submanifolds defined by constraints, and  \cite{brofos21a_Implicit_Midpoint_Integrator} evaluated  implicit midpoint integrators for RHMC. In these works, numerical simulation and certain properties including reversibility of these integrators are studied, but a rigorous analysis of non-asymptotic mixing time for the RHMC algorithm with implementable numerical integrators is still missing.

Though progress has been made, compared to MCMC algorithms in the Euclidean spaces, those on Riemannian manifolds still fall behind in terms of non-asymptotic mixing time guarantees. For log-concave distributions supported on $\real^n$ with condition number $\kappa$, \cite{andrieu_explicit_2024} proved a tight mixing time of $\Ot(\kappa n)$ for RWM. \cite{Wu_minimax_2022} proved a tight mixing time of $\Ot(\kappa n^{\frac12})$ for MALA, and \cite{chen_when_2026} proved a mixing time of $\Ot(\kappa n^\frac{1}{4})$ for HMC with leapfrog integrator over strongly Hessian Lipshitz distributions. However, similar bounds are missing for generalizations of RWM,MALA,HMC to Riemanian manifolds. For example, \cite{mangoubi_rapid_2018} proved a mixing time in Wasserstein distance of $\Ot(\frac{\Ksec}{k})$ for geodesic walk (without Metropolis) on Riemannian manifolds with sectional curvatures satisfying $0<k\preceq \Sec\preceq \Ksec$. Later \cite{goyal2019sampling} bounded mixing time for geodesic walk for sampling uniformly from a bounded set on a manifold $(\cM,g)$ with $\Sec\geq 0$ and Riemannian curvature tensor $\vecnormF{R}$ upper bounded.

\section{Assumptions and Main Results}\label{sec:assumptions_and_results}

Before introducing our main result (Theorem~\ref{th:mixing_under_warm}), we introduce some assumptions on the underlying manifold (Assumption~\ref{assump:manifold_regularity}), the smoothness of target probability distributions (Assumption~\ref{assump:density_regularity}), and the isoperimetric/concentration properties of the target probability distributions (Assumption \ref{assump:isop}).

First we give the smooth assumptions of the Riemannian manifold $(\cM,g)$.   The operator norms of $R$ and $\nabla R$ are given pointwise by Eq.\eqref{eq:R_op_norm_def}. 

\begin{assumption}\label{assump:manifold_regularity}
$(\cM,g)$ is a complete Riemannian manifold without boundary, and its Riemann curvature tensor $R$ satisfies
\begin{itemize}
    \item There exists constant $K\geq0$ such that $\vecnormop{R}\leq K$,
    \item There exists constant $G\geq0$ such that $\vecnorm{\nabla R}{\mathrm{op}}\leq G$,
\end{itemize}
where the above bounds are interpreted to hold pointwise on $(\cM,g)$. 
\end{assumption}

Note that these two assumptions hold  for compact manifold, see \cite[Theorem 2.7]{criscitiello_accelerated_2023}. Next we assume the smoothness of target probability distributions $\pi$ defined on $(\cM,g)$.

\begin{assumption}\label{assump:density_regularity}
The function $f:\cM\to\real$ in target probability measure given in Eq.\eqref{eq:target} is continuously differentiable and $L$-smooth. That is, for all $x\in \cM$ and $v\in T_x\cM$, 
\begin{equation*}
    \abss{f(\exp_{x}(v))-f(x)-\angles{v,\gradf(x)}}\leq \frac{L}{2}\vecnorm{v}x^2. 
\end{equation*}
\end{assumption}
We mention that the above condition is equivalent to $\nabla f$ being $L$-Lipschitz. If $f$ is furthur assumed twice continuous differentiable, $f$ is $L$-smooth if and only if its Hessian on $(\cM,g)$ satisfies $\vecnorm{\operatorname{Hess}_gf (x)}{\mathrm{op}}\leq L$. See \cite[Corollary 10.47]{boumal_introduction_2023}. 

\begin{assumption}\label{assump:isop}
The target probability measure $\pi$ defined on the Borel sets of $(\cM,g)$ satisfies the isoperimetry:
\begin{equation*}
\pi^+(A)\geq \isop\cdot\min \braces{\pi(A),1-\pi(A)}.
\end{equation*}
$\pi^+$ denotes the Minkowski content (see \cite[Sec 2.1]{ledoux_concentration_2005}) defined under the Riemannian distance,
\begin{equation*}
d(x,y)\defn \underset{\gamma}\inf\int_0^1 \angles{\gamma'(s),\gamma'(s)}^{\frac12} ds,
\end{equation*}
where the infimum is taken over piecewise continuously differentiable $\gamma:[0,1]\to\cM$ connecting $\gamma(0)=x$ to $\gamma(1)=y$. 
\end{assumption}
Since we assume $(\cM,g)$ to be complete, the Hopf-Rinow theorem ensures that the infimum above is attained by a minimizing geodesic as long as $d(x,y)<\infty$. Moreover, the above isoperimetric inequality defined by Minkowski content is equivalent to the following three-set isoperimetric inequality, which we summarize as Fact \ref{fact:3_set_isop}.   

\begin{fact}[three-set isoperimetric inequality]\label{fact:3_set_isop}
The probability measure $\pi$ on $(\cM,g)$ satisfies Assumption \ref{assump:isop} if and only if for any measurable partition $\cM=A_1\sqcup A_2\sqcup A_3$, 
\begin{equation*}
    \pi(A_3)\geq \psi\cdot  d(A_1,A_2)\cdot \min\braces{\pi(A_1),\pi(A_2)},
\end{equation*}
where $d(A_1,A_2)\defn \inf_{x\in A_1,y\in A_2}d(x,y)$. 
\end{fact}

The connection between isoperimetric inequality of boundary measure (Assumption~\ref{assump:isop}) and three-set isoperimetric inequality has been established. See \cite[Theorem 1]{rothaus_analytic_1985}, \cite[Section 2\&4]{bobkov_connections_1997}. \cite[Lemma 14]{andrieu_explicit_2024} provides a specific proof, which can be easily extended to Riemannian manifolds and taking its \textit{isoperimetric minorant} to be $\tilI_\pi(p)\defn \isop\cdot \min\braces{p,1-p}$ for $p\in (0,1)$. So we omit the proof of Fact \ref{fact:3_set_isop}.

\begin{theorem}[mixing time under warm start]\label{th:mixing_under_warm}
Assume $\cM$ is a complete Riemannian manifold  with $\vecnormop{R}\leq K$ and $\vecnormop{\nabla R}\leq G$ (Assumption \ref{assump:manifold_regularity}), and a probability measure $\pi$ defined on $\cM$ is $L$-log-smooth (Assumption \ref{assump:density_regularity}) and has isoperimetry constant $\isop>0$ (Assumption~\ref{assump:isop}). 

We define $\Upsilon$ to be the generalized smoothness of the distribution $\pi$ on $\cM$ given by
\begin{equation*}
\Upsilon\defn \max\braces{K,L,G^{\frac23}}.
\end{equation*}
Fix an error tolerance $\epsilon \in (0,1)$ and an $M$-warm initial law $x_0\sim \mu_0$ relative to $\pi$. If we set other inputs of Algorithm \ref{algo_geodesic_walk} with finite $r>0$ such that
\begin{equation}\label{eq:inputs_choice}
\begin{aligned}
\Upsilon^{\frac12}\cdot r&\leq \frac{1}{10},\quad N\geq C\max\braces{1,\frac{n}{\isop^2 r^2}} \ln(\frac{\sqrt{M}}{\epsilon}),
\end{aligned}
\end{equation}
where $C>0$ is a universal constant, then the probability distribution $\mu_N$ of $x_N$ satisfies $\tvdist{\mu_N}{\pi}\leq \epsilon$. 
\end{theorem}

Note that in Theorem \ref{th:mixing_under_warm} for $\Upsilon>0$, choosing $r\defn \frac{1}{10}\Upsilon^{-1}$ and 
\begin{equation*}
N\defn C\max\braces{1,\frac{n}{\psi^2}\max\braces{K,L,G^{\frac23}}}\ln(\frac{\sqrt{M}}{\epsilon})
\end{equation*}
guarantees the distribution $\mu_N$ of $x_N$ satisfies 
$\tvdist{\mu_N}{\pi}\leq \epsilon$. 

\section{Examples of Distributions on Manifolds}\label{sec:examples_manifolds}
We illustrate some specific examples of probability distributions supported on Riemannian manifolds that are of both theoretical interest and practical use in Bayesian statistics. We emphasize that for specific probability distributions on manifolds, the smooth parameters $K,G,L$ in Theorem \ref{th:mixing_under_warm} can usually be found by direct computation. While the isoperimetry $\psi$ is difficult to bound directly, it can still be bounded by the following
Bakry-\'Emery curvature-dimension condition generalized to Riemannian manifolds.

\begin{fact}[{\cite[Corollary 1.4]{milman_sharp_2015}}]\label{fact:curvature_dim_cond}
Let $(\cM,g)$ denote a complete and connected smooth Riemannian manifold, and let $\pi$ denote a probability measure on $\cM$ having density $\pi(x)\propto e^{-f(x)}\det g(x)^{\frac12}dx$ with $f\in C^2(\cM)$ . If there exists $\rho> 0$, such that for every point in $\cM$ we have
\begin{equation*}
\Hess(f)+\Ric \succeq \rho g,
\end{equation*}
then for every Borel subset $A\subseteq \cM$, we have
\begin{equation*}
\pi^+(A)\geq  \sqrt{\frac{2}{\pi}}\cdot \sqrt{\rho} \cdot \min\braces{\pi(A),1-\pi(A)},
\end{equation*}
where $\pi^+$ denotes the Minkowski content under Riemannian distance.
\end{fact}
Note that Fact \ref{fact:curvature_dim_cond} is Case 6 in Corollary 1.4 in \cite{milman_sharp_2015}, where we inserted the well-known lower bound $I_\gamma(t)\geq \sqrt{\frac{2}{\pi}}\min\braces{t,1-t}$ for the \textit{isoperimetric profile} of 1d standard normal distribution. The proof is omitted and can be found in \cite{milman_sharp_2015}. 
\subsection{Log-concave Distributions on Euclidean Space}
In the Euclidean space $(\cM,g)=(\real^n,\Ind_n)$, Algorithm~\ref{algo_geodesic_walk} reduces to RWM for a general distribution $\pi(x)\propto e^{-f(x)}dx$ supported on the Euclidean space.  The following Corollary \ref{cor:Euclidean_space} recovers the established tight mixing time of $\Ot(\kappa n)$ mixing time in \cite{andrieu_explicit_2024}. Note that our proposal $\Normal(0,\frac{r^2}{n}\Ind_n)$ already involves a $1/n$-factor, thus the scaling of step-size is the same as the scaling in \cite{chen2018fast,chen_fast_2020,andrieu_explicit_2024}.

\begin{corollary}\label{cor:Euclidean_space}
Assume $\pi\propto e^{-f(x)}dx$ is a probability measure defined on $\real^n$, where $f$ is twice continuously differentiable and there exists constants $L\geq m>0$, 
\begin{equation*}
    m\Ind_n\preceq \nabla^2 f(x)\preceq L\Ind_n,
\end{equation*}
at every point $x\in\real^n$. For an error tolerance $\epsilon\in (0,1)$, assume the start point $x_0$ follows a $M$-warm probability distribution $\mu_0$ on $\cM$, and we set inputs of Algorithm \ref{algo_geodesic_walk} with
\begin{equation}
\begin{aligned}
r&\defn \frac{1}{10}{L^{-\frac12}},\quad N\geq C\max\braces{1,{ n}\cdot\frac{L}{m}}\cdot \ln(\frac{\sqrt{M}}{\epsilon}),
\end{aligned}
\end{equation}
where $C>0$ is a universal constant, then distribution $\mu_N$ of $x_N$ satisfies $\tvdist{\mu_N}{\pi}\leq \epsilon$. 
\end{corollary}

To deduce Corollary \ref{cor:Euclidean_space} from Theorem \ref{th:mixing_under_warm}, we set $(\cM,g)=(\real^n,\Ind_n)$, and $K=G=0$ in Assumption \ref{assump:manifold_regularity}. Moreover,  $f$ is $L$-smooth. Finally, the Assumption~\ref{assump:isop} is satisfied with $\psi\geq\sqrt{{2m}/{\pi}}$ by curvature-dimension condition of strongly log-concave measures.
So Theorem~\ref{th:mixing_under_warm} implies the result.

\subsection{Uniform Distributions on Positively-Curved Manifolds}

Another interesting example is  uniform distributions of manifolds with postive sectional curvatures lower bounded by $k>0$. For linearly independent $u,v\in T_x\cM$, the sectional curvature of the
plane that they span is 
\begin{equation*}
\operatorname{Sec}_x(u,v)\defn\frac{\angles{R(u,v)v,u}_x}
{\vecnorm{u}x^2\vecnorm{v}x^2-\angles{u,v}_x^2}.
\end{equation*}
We say sectional curvature lower bounded by $k>0$ if for every $x\in \cM$, and linearly independent $u,v\in T_x\cM$, we have
\begin{equation*}
    \Sec_x(u,v)\geq k.
\end{equation*}
In this case, $f\equiv 0$ in Eq.\eqref{eq:target} and the acceptance probability in Algorithm \ref{algo_geodesic_walk} is always $1$. Theorem \ref{th:mixing_under_warm} then implied a mixing time of $\Ot(\max\braces{1,\frac1k\max\braces{K,G^{2/3}}})$ geodesic walk for uniform sampling. We note that this is independent of the dimension $n$. This matches the dimension-free mixing time of $\Ot(\frac{\Ksec}{k})$ proved in \cite{mangoubi_rapid_2018}, where $\Ksec>0$ is an upper bound for the sectional curvatures. We note that our proposal is $v\sim \Normal(0,\frac{r^2}{n}\Ind_n)$, thus $\vecnorm{v}{}\asymp r$ with high probability when dimension $n$ is large, and this matches proposing velocities from a sphere with dimension-free radius $r$ as in \cite{mangoubi_rapid_2018}.

There are several differences between \cite{mangoubi_rapid_2018} and Corollary \ref{cor:uniform_positively_manifolds}. First, \cite{mangoubi_rapid_2018} proved the mixing time in Wasserstein distance through coupling of velocities, while Corollary \ref{cor:uniform_positively_manifolds} proved a mixing time in TV-distance through conductance. Second, Corollary \ref{cor:uniform_positively_manifolds} requires a stronger smoothness condition than \cite{mangoubi_rapid_2018}, since the operator norm upper bound $\vecnormop{R}\leq K$ implies that $\Sec \leq K$. Moreover, Corollary \ref{cor:uniform_positively_manifolds} requires $\vecnormop{\nabla R}< \infty$, this is due to the proof of Lemma \ref{lem:TV_proposal} requires this for integration by parts to work. 

\begin{corollary}[uniform on positively-curved manifolds]\label{cor:uniform_positively_manifolds}
Let $\cM$ be a connected Riemannian manifold with dimension $n\geq 2$ with $\vecnormop{R}\leq K$ and $\vecnormop{\nabla R}\leq G$. We further assume 
there exists $k>0$ such that at every $x\in \cM$, the sectional curvature satisfies $\Sec_x\geq k$.  The uniform distribution on manifold on $\cM$ is given by 
\begin{equation*}
d\pi(x)\propto d\vol_g(x),
\end{equation*}
Fix an error tolerance $\epsilon \in (0,1)$ and an $M$-warm initial law $x_0\sim \mu_0$ relative to $\pi$.  If we set other inputs of Algorithm \ref{algo_geodesic_walk} such that 
\begin{equation*}
\begin{aligned}
r&\defn \frac{1}{10\max\braces{K^{\frac12},G^{\frac13}}},\\
N&\geq C \max\braces{1, \frac{1}{k}\max\braces{K,G^{\frac23}}}\ln\parenth{\frac{\sqrt{M}}{\epsilon}},
\end{aligned}
\end{equation*}
where $C>0$ is a universal constant, then the probability distribution $\mu_N$ of $x^{(N)}$ satisfies $\tvdist{\mu_N}{\pi}\leq \epsilon$. 
\end{corollary}

The $n$ factor in the lower bound of $N$ in Theorem \ref{th:mixing_under_warm} disappears because the Ricci curvature tensor is lower bounded by $(n-1)k$. So the Bakey-\'Emery condition in Fact  \ref{fact:curvature_dim_cond} implies an isoperimetric constant $\psi\geq \sqrt{\frac2\pi (n-1)k}$, which cancels with the $n$ factor. The proof of Corollary \ref{cor:uniform_positively_manifolds} is left to Appendix~\ref{appendix:specific_distri_proof}. 

As a special case of Corollary \ref{cor:uniform_positively_manifolds}, geodesic walk mixes in $\Ot(1)$ steps for uniform spheres since $K=k$ and $G=0$. We use $S^{n-1}\defn \braces{x\in\real^{n}|\sum_{i=1}^{n}x_i^2=1}$ to denote the unit sphere in $\real^{n}$. We also view $S^{n-1}$ as a Riemannian submanifold of $\real^{n}$ so that $S^{n-1}$ is equipped with the Riemannian metric $g$ induced from standard Euclidean metric in $\real^{n}$.

\begin{corollary}[uniform on spheres]\label{cor:uniform_sphere}
Fix $n\geq 3$, let $(\cM,g)$ be $S^{n-1}$ with Riemann metric tensor $g$ induced from $\real^{n}$. Let $\pi(x)\propto d\vol_g(x)$. Fix an error tolerance $\epsilon \in (0,1)$ and an $M$-warm initial law $x_0\sim \mu_0$ relative to $\pi$, and we set other inputs of Algorithm \ref{algo_geodesic_walk} such that 
\begin{equation*}
r\defn \frac{1}{10},\quad N\geq C\ln\parenth{\frac{\sqrt{M}}{\epsilon}},
\end{equation*}
where $C>0$ is a universal constant, then the probability distribution $\mu_N$ of $x^{(N)}$ satisfies $\tvdist{\mu_N}{\pi}\leq \epsilon$. 
\end{corollary}

\subsection{Bingham-von Mises-Fisher Distributions on Spheres/Stiefel Manifolds}

In this section, we apply Theorem \ref{th:mixing_under_warm} to Bingham-von Mises-Fisher distributions defined on spheres and more generally, Stiefel manifolds. 

The Bingham distribution (\cite{bingham_antipodally_1974}) defined by matrix $A\in\real^{n\times n}$  has density function $d\pi\propto \exp\parenth{x\tp Ax}$ on sphere $S^{n-1}$. Bingham distributions have wide applications in geological modelling \cite{kunze_bingham_2004,yamaji_clustering_2011}, medical imaging \cite{sotiropoulos_ball_2012,tariq_binghamnoddi_2016}, and pose/orientation tracking \cite{gilitschenski2015unscented,gilitschenski2019deep}. On the other hand, von Mises-Fisher distribution (\cite{fisher_dispersion_1953}) defined by vector $b\in\real^n$ has density $d\pi\propto \exp\parenth{b\tp x}$ on sphere $S^{n-1}$. It was applied in paleomagnetic data analysis \cite{fisher_dispersion_1953}, natural language processing \cite{xu_spherical_2018,kumar2018von} and speech recognition \cite{brummer_probabilistic_2022,silnova2023toroidal}. These two classes of distributions can be combined into the Bingham-von Mises-Fisher (BMF) distribution $d\pi\propto \exp(x\tp Ax+b\tp x)$ on $S^{n-1}$.  BMF distributions on $S^{n-1}$ attract lasting interest in statistical modelling \cite{kent_fisher-bingham_1982,peel_fitting_2001,hamelryck_sampling_2006,lan_flexible_2020}. The numerical simulation of BMF distributions is also actively studied \cite{kume_saddlepoint_2005,nakayama_holonomic_2011,kume_exact_2018,kent_new_2018,chen_maximum_2021,fischer_steins_2026}. 

We show that the geodesic walk Metropolis can be applied to BMF distributions on sphere $S^{n-1}$. By treating the combined distribution, we not only consider the general scenario, but also show the generalizability of Theorem \ref{th:mixing_under_warm}.

\begin{corollary}[Bingham-von Mises-Fisher on spheres]\label{cor:bingham_sphere}
Assume $n\geq 3$, the Bingham-von Mises-Fisher distributions are probability distributions defined on $S^{n-1}$ given by 
\begin{equation}\label{eq:BMF_sphere_def}
d\pi(x)\propto \exp\parenth{x\tp A x+b\tp x} d\vol_g(x)
\end{equation}
For fixed symmetric matrix $A\in\real^{n\times n}$ and vector $b\in\real^{n}$. We define
\begin{equation*}
    \Delta=2\eigenmax(A)-2\eigenmin(A)+\enorm{b},
\end{equation*}
where $\eigenmax$ and $\eigenmin$ denote the largest/smallest eigenvalues respectively. Assume $\Delta$ satisfies $\Delta<{n-2}$. 
Fix an error tolerance $\epsilon \in (0,1)$ and an $M$-warm initial law $x_0\sim \mu_0$ relative to $\pi$.  If we set other inputs of Algorithm \ref{algo_geodesic_walk} such that 
\begin{equation*}
\begin{aligned}
r&\defn \frac{1}{10}\min\braces{1,\Delta^{-\frac12}},\\
N&\geq{ C \max\braces{1, \frac{(n-1)}{(n-2-\Delta)} \max\braces{1,\Delta}}\ln\parenth{\frac{\sqrt{M}}{\epsilon}}},
\end{aligned}
\end{equation*}

where $C>0$ is a universal constant, then the probability distribution $\mu_N$ of $x^{(N)}$ satisfies $\tvdist{\mu_N}{\pi}\leq \epsilon$. 
\end{corollary}

Bingham distributions are also studied in \cite{ge_efficient_2021}, where a carefully designed rejection sampler is proved to provide a sample in expected time $\mathrm{poly}(\Delta,n)$.  \cite{power_complexity_2026} further showed each independent sample can be drawn with $\Ot(n^{3/2})$ expected proposals using rejection sampling. The above results hold independent of the value of $\Delta$. 
We notice that if we assume $n-2-\Delta\geq c$ for some universal constant $c>0$, then Corollary \ref{cor:bingham_sphere} implies a explicit polynomial mixing time of $\Ot(n\Delta)$. If we furthur assume that $\Delta$,$M$,$\epsilon>0$ are fixed, then a dimension-independent mixing time of $O(\max\braces{1,\Delta}\log(\frac{\sqrt{M}}{\epsilon}))$ is implied for Algorithm \ref{algo_geodesic_walk}. Under these scenarios, we obtained an sharper bound than \cite{ge_efficient_2021,power_complexity_2026}. 

We delay the proof of Corollary \ref{cor:bingham_sphere} to Appendix \ref{appendix:specific_distri_proof}, where we require $\Delta<n-2$ so that the Bakry-\'Emery condition in Fact \ref{fact:curvature_dim_cond} is satisfied. It is not clear if this requirement is necessary. However, we do expect geodesic walk Metropolis mixes slow to sample Eq.\eqref{eq:BMF_sphere_def} in certain regime. A Bingham distribution ($b=0$) has two antipodal modes when the largest eigenvalue is simple. When the distribution is concentrated around the two modes, it is intuitively difficult for a MCMC algorithm relying only on local information (like geodesic walk Metropolis) to mix well.

For large $\Delta$, instead of using Bakry-\'Emery condtion, the isoperimetric constant can be bounded by comparing against uniform distributions on spheres, we leave this as Lemma~\ref{lem:isop_BMF_spheres_uniform} in Appendix \ref{appendix:specific_distri_proof}. Inserting the isoperimetric constant in Lemma \ref{lem:isop_BMF_spheres_uniform}, we get a mixing time which is independent of $n$, but exponential in $\eigenmax(A)-\eigenmin(A)$ and $\enorm{b}$, which we summarize as Corollary \ref{cor:bingham_sphere_exp}.

\begin{corollary}\label{cor:bingham_sphere_exp}
To sample from the BMF distribution on spheres defined in Eq.\eqref{eq:BMF_sphere_def} for symmetric matrix $A\in\real^{n\times n}$ and vector $b\in\real^{n}$ with $n\geq 3$. We define
\begin{equation*}
    \Delta=2\eigenmax(A)-2\eigenmin(A)+\enorm{b},
\end{equation*}
where $\eigenmax$/$\eigenmin$ denote the largest/smallest eigenvalues respectively. Fix an error tolerance $\epsilon \in (0,1)$ and an $M$-warm initial law $x_0\sim \mu_0$ relative to $\pi$.  If we set other inputs of Algorithm \ref{algo_geodesic_walk} such that 
\begin{equation*}
\begin{aligned}
r&\defn \frac{1}{10}\min\braces{1,\Delta^{-\frac12}},\\
N&\geq{ C \max\braces{1,  \max\braces{1,\Delta}\exp\parenth{{\Delta}+3\enorm{b}}}\ln\parenth{\frac{\sqrt{M}}{\epsilon}}},
\end{aligned}
\end{equation*}
where $C>0$ is a universal constant, then the probability distribution $\mu_N$ of $x^{(N)}$ satisfies $\tvdist{\mu_N}{\pi}\leq \epsilon$. 
\end{corollary}
Corollary \ref{cor:bingham_sphere_exp} can be proved the same way as Corollary \ref{cor:bingham_sphere} by inserting the isoperimetric constant $\psi$ computed in Lemma \ref{lem:isop_BMF_spheres_uniform}, so we omit the proof in this paper.

Furthermore, BMF distributions in Eq.\eqref{eq:BMF_sphere_def} can also be defined on $n\times p$ orthogonal matrices, which is called Stiefel manifold. Let $\St\parenth{n,p}$ denote $\braces{X\in \real^{n\times p} |X\tp X=\Ind_p }$. We view $\St(n,p)$ as a Riemannian submanifold of $\real^{n\times p}$ so that $\St(n,p)$ is equipped with Riemannian metric $g$ induced from standard Euclidean metric on $\real^{n\times p}$. That is,
\begin{equation*}
    \angles{U,V}_X=\trace\parenth{V\tp U}.
\end{equation*}

Sampling from BMF distributions supported on orthogonal matrices is an important topic in Bayesian statistics. In Bayesian factor analysis and Bayesian principal component analysis, the posterior distributions are BMF distributions on $n\times p$ orthonormal matrices. The orthonormal matrices can be viewed as a Riemannian submanifold of $\real^{n\times p}$. See \cite{hoff_simulation_2009,pourzanjani_bayesian_2021,jauch_monte_2021,park_bayesian_2024} for this particular setup. We extend the mixing time upper bound to the BMF distributions on Stiefel manifolds in Corollary \ref{cor:bingham_Stiefel}.

\begin{corollary}[Bingham-von Mises-Fisher on Stiefel Manifolds]\label{cor:bingham_Stiefel}
The Bingham-von Mises-Fisher distributions are probability distributions defined on $\St(n,p)$ by
\begin{equation*}
    d\pi(X)\propto \exp\braces{\trace(C\tp X)+\trace\parenth{BX\tp A X}} d\vol_g(X),
\end{equation*}
where $A\in \real^{n\times n}$ is a symmetric matrix and $B\in\real^{p\times p}$ is a diagonal matrix, and $C\in\real^{n\times p}$ is arbitray. Let $\Delta$ denots the quantity
\begin{equation*}
\Delta\defn {2\parenth{\eigenmax(A)-\eigenmin(A)}\vecnormop{B}+\vecnormop{C}}.
\end{equation*}
We assume that $\Delta<n-p-1$. For an error tolerance $\epsilon\in (0,1)$, If the start point $x_0$ follows a $M$-warm probability distribution $\mu_0$ on $\cM$.

If we set other inputs of Algorithm \ref{algo_geodesic_walk} such that
\begin{equation}
\begin{aligned}
r&\defn \frac{1}{10}\min\braces{\frac12,\Delta^{-\frac12}},\\
N&\geq C\max\braces{1,\frac{D}{(n-p-1-\Delta)}\max\braces{1,\Delta}}\cdot \ln(\frac{\sqrt{M}}{\epsilon}),
\end{aligned}
\end{equation}
where $D\defn np-\frac{p(p+1)}{2}$ denotes the dimension of the manifold $\St(n,p)$ and $C>0$ is a universal constant, then the probability distribution $\mu_N$ of $x_N$ satisfies $\tvdist{\mu_N}{\pi}\leq \epsilon$. 
\end{corollary}

The proof of Corollary \ref{cor:bingham_Stiefel} is left to Appendix \ref{appendix:specific_distri_proof}. Similar to Corollary \ref{cor:bingham_sphere} for BMF distritbuions on spheres, we require $\Delta <n-p-1$ for the Bakry-\'Emery condition to hold.

\section{Major Lemmas and Proof Framework}\label{sec:proof_framework}
In this section, we introduce the proof framework. We upper bound the mixing time by obtaining a lower bound for the conductance of transition kernel $\cT$. The conductance of a $\pi$-reversible Markov transition kernel $\cT$ is defined as:
\begin{equation}\label{eq:conductance_def}
    \Phi(\transition)\defn \underset{A}{\inf}\frac{\int_A \transition_x(A^c)\pi(dx)}{\min\braces{\pi(A),1-\pi(A)}},
\end{equation}
where the infimum is taken over measurable set $A$ such that $\pi(A)\in(0,1)$.  For a reversible lazy Markov transition kernel $\widetilde{\cT}$, with $M$-warm initial distribution $\mu$,its converges to the stationary distribution $\pi$ in
\begin{equation}\label{eq_Lovas}
    \tvdist{\widetilde{\cT}^k(\mu_0)}{\pi}\leq \sqrt{M}\parenth{1-\frac12\Phi(\widetilde{\cT})^2}^k.
\end{equation}
Eq.\eqref{eq_Lovas} is well-known and can be found in \cite{lovasz1993random,lovasz_hit-and-run_1999}. Assume in Algorithm \ref{algo_geodesic_walk} we set $r>0$ such that
\begin{equation*}
\Upsilon^{\frac12}\cdot r\leq \frac{1}{10}
\end{equation*}
and we show the conductance of the transition kernel $\transition$ can be lower bounded by
\begin{equation*}
\Phi(\transition)\geq \frac{1}{C}\min\braces{1,\frac{\isop\cdot r}{\sqrt{n}}},
\end{equation*}
where $C>0$ is a universal constant. To achieve this, we first need the overlap of proposal distributions between two close points $x,y\in \cM$, which is listed as Lemma \ref{lem:TV_proposal}. 

\begin{lemma}\label{lem:TV_proposal}
Let $(\cM,g)$ be a complete Riemannian manifold under Assumption \ref{assump:manifold_regularity}. We let the step-size $r>0$ in proposal distribution given by Eq.\eqref{eq:proposal} satisfies 
\begin{equation*}
\max\braces{K^{1/2},G^{1/3}}\cdot r\leq\frac{1}{10},    
\end{equation*}
then for any $x,y\in\cM$ such that $d(x,y)\leq \frac{r}{25\sqrt{n}}$, we have
\begin{equation*}
\tvdist{\proposal_x}{\proposal_y}\leq \frac1{10}.
\end{equation*}
\end{lemma}
For Euclidean spaces, $\proposal_x$ and $\proposal_y$ are Gaussian distributions, and the KL-divergence between $\proposal_x$ and $\proposal_y$ has closed-form expression, thus Lemma~\ref{lem:TV_proposal} follows from Pinsker inequality. See \cite{dwivedi_log-concave_2019,chen_fast_2020,chen_simple_2023,bou-rabee_mixing_2023,andrieu_explicit_2024} for this approach. 

One contribution of this paper is that this TV-distance bound is generalized to a general Riemannian manifold. Instead of using KL-divergence and Pinsker inequality, we directly bound the TV-distance based on testing functions $h:\cM\to\real$ with $\vecnorm{h}{\infty}\leq 1$. 

This approach does not require the uniqueness of geodesics between $x$ and $\exp_x(v)$. We only require that $\exp_x(v)$ is not a conjugate point, which is equivalent to requiring $d\exp_{x,v}$ to be invertible. With high probability, the velocity $v$ has length smaller than $K^{-1/2}$ by Gaussian concentration. comparison against spheres \cite[Theorem 11.12]{lee_introduction_2018} gurarantees that $\exp_x(v)$ is not a conjugate point.

\begin{figure}[ht]
\centering
\begin{tikzpicture}[
  font=\sffamily, text=ink, line cap=round, line join=round,
  velocity/.style={line width=1.25pt,-{Stealth[length=3.0mm,width=2.1mm]}},
  hidden/.style={dash pattern=on 2pt off 2pt},
  point/.style={circle,fill=ink,inner sep=1.8pt},
  labelbox/.style={fill=white,fill opacity=.9,text opacity=1,inner sep=1.6pt}
]
\begin{scope}
\def\R{2.55}
\def\elev{31}
\def\eps{11}
\def\beta{-45}
\def\arrowScale{.145} 
\pgfmathsetmacro\se{sin(\elev)}
\pgfmathsetmacro\ce{cos(\elev)}
\pgfmathsetmacro\speed{pi-rad(\eps)}

\shade[ball color=blue!9,opacity=.45] (0,0) circle (\R);
\draw[grid,line width=.7pt] (0,0) circle (\R);
\draw[grid,hidden] plot[domain=0:180,samples=80,variable=\a]
  ({\R*cos(\a)},{\R*\se*sin(\a)});
\draw[grid!80] plot[domain=180:360,samples=80,variable=\a]
  ({\R*cos(\a)},{\R*\se*sin(\a)});

\foreach \phi/\width/\opacity in {-135/1.30/1,-85/.90/.65,45/.90/.65}{
  \pgfmathsetmacro\horizon{atan2(\se,\ce*sin(\phi))}
  \draw[blue,line width=\width pt,opacity=\opacity,hidden]
    plot[domain=\horizon:180,samples=70,variable=\a]
    ({\R*sin(\a)*cos(\phi)},
     {\R*(\se*sin(\a)*sin(\phi)+\ce*cos(\a))});
  \draw[blue,line width=\width pt,opacity=\opacity]
    plot[domain=0:\horizon,samples=100,variable=\a]
    ({\R*sin(\a)*cos(\phi)},
     {\R*(\se*sin(\a)*sin(\phi)+\ce*cos(\a))});
}

\pgfmathsetmacro\horizon{atan2(\se,\ce*sin(\beta))}
\draw[green,line width=1.5pt,hidden]
  plot[domain=\horizon:180,samples=60,variable=\a]
  ({\R*sin(\a)*cos(\beta)},
   {\R*(\se*sin(\a)*sin(\beta)+\ce*cos(\a))});
\draw[green,line width=1.5pt]
  plot[domain=\eps:\horizon,samples=100,variable=\a]
  ({\R*sin(\a)*cos(\beta)},
   {\R*(\se*sin(\a)*sin(\beta)+\ce*cos(\a))});

\draw[amber,line width=2.0pt]
  plot[domain=0:\eps,samples=20,variable=\a]
  ({\R*sin(\a)*cos(\beta)},
   {\R*(\se*sin(\a)*sin(\beta)+\ce*cos(\a))});
\coordinate (sphere-x) at (0,{\R*\ce});
\coordinate (sphere-z) at (0,{-\R*\ce});
\coordinate (sphere-y) at ({\R*sin(\eps)*cos(\beta)},
  {\R*(\se*sin(\eps)*sin(\beta)+\ce*cos(\eps))});

\foreach \phi/\name/\pos in {-135/v/above left}{
  \draw[velocity,blue] (sphere-x) --
    ++({\arrowScale*\R*pi*cos(\phi)},
       {\arrowScale*\R*pi*\se*sin(\phi)})
    node[\pos,labelbox,text=blue] {$\name$};
}
\draw[velocity,green] (sphere-y) --
  ++({\arrowScale*\R*\speed*cos(\eps)*cos(\beta)},
     {\arrowScale*\R*\speed*(\se*cos(\eps)*sin(\beta)-\ce*sin(\eps))})
  node[above right,labelbox,text=green] {$u$};

\node[point,label={[labelbox]above left:$x$}] at (sphere-x) {};
\node[point,fill=green,label={[labelbox,text=green]above right:$y$}] at (sphere-y) {};
\node[point,label={[labelbox]below:$z$}] at (sphere-z) {};
\end{scope}

\begin{scope}[xshift=6.1cm,declare function={
  px(\h,\a)=-1.4*cos(\a);
  py(\h,\a)=1.4*(.92*\h+sqrt(1-.92^2)*sin(\a));
}]
\pgfmathsetmacro\L{(2.55/1.4-sqrt(1-.92^2))/.92}
\def\a{35}
\def\eps{11}
\def\d{.27}
\def\arrowScale{.30} 
\pgfmathsetmacro\b{\a+\eps}
\pgfmathsetmacro\speed{pi-rad(\eps)}
\pgfmathsetmacro\endangle{\a+180}
\pgfmathsetmacro\otherend{\a-180}
\pgfmathsetmacro\frontend{(180-\b)/(180-\eps)}

\shade[top color=blue!5,bottom color=blue!13,middle color=white]
  ({px(-\L,0)},{py(-\L,0)}) -- ({px(\L,0)},{py(\L,0)})
  -- plot[domain=0:180,samples=80,variable=\q] ({px(\L,\q)},{py(\L,\q)})
  -- ({px(-\L,180)},{py(-\L,180)})
  -- plot[domain=180:360,samples=80,variable=\q] ({px(-\L,\q)},{py(-\L,\q)}) -- cycle;
\draw[grid,line width=.75pt]
  ({px(-\L,0)},{py(-\L,0)}) -- ({px(\L,0)},{py(\L,0)});
\draw[grid,line width=.75pt]
  ({px(-\L,180)},{py(-\L,180)}) -- ({px(\L,180)},{py(\L,180)});
\foreach \h in {-\L,\L}{
  \draw[grid,hidden] plot[domain=180:360,samples=80,variable=\q]
    ({px(\h,\q)},{py(\h,\q)});
  \draw[grid,line width=.75pt] plot[domain=0:180,samples=80,variable=\q]
    ({px(\h,\q)},{py(\h,\q)});
}
\draw[grid!40] ({px(-\L,90)},{py(-\L,90)}) -- ({px(\L,90)},{py(\L,90)});

\draw[blue,line width=1.25pt,hidden]
  plot[domain=180:\endangle,samples=35,variable=\q] ({px(0,\q)},{py(0,\q)});
\draw[blue!65,line width=1.0pt,hidden]
  plot[domain=0:\otherend,samples=80,variable=\q] ({px(0,\q)},{py(0,\q)});
\draw[blue,line width=1.25pt]
  plot[domain=\a:180,samples=90,variable=\q] ({px(0,\q)},{py(0,\q)});
\draw[blue!65,line width=1.0pt]
  plot[domain=\a:0,samples=35,variable=\q] ({px(0,\q)},{py(0,\q)});

\draw[green,line width=1.5pt,hidden]
  plot[domain=\frontend:1,samples=40,variable=\t]
  ({px(\d*(1-\t),\b+(180-\eps)*\t)},
   {py(\d*(1-\t),\b+(180-\eps)*\t)});
\draw[green,line width=1.5pt]
  plot[domain=0:\frontend,samples=90,variable=\t]
  ({px(\d*(1-\t),\b+(180-\eps)*\t)},
   {py(\d*(1-\t),\b+(180-\eps)*\t)});

\draw[amber,line width=2pt]
  plot[domain=0:1,samples=30,variable=\t]
  ({px(\d*\t,\a+\eps*\t)},{py(\d*\t,\a+\eps*\t)});
\coordinate (cylinder-x) at ({px(0,\a)},{py(0,\a)});
\coordinate (cylinder-y) at ({px(\d,\b)},{py(\d,\b)});
\coordinate (cylinder-z) at ({px(0,\endangle)},{py(0,\endangle)});

\pgfmathsetmacro\vx{1.4*pi*sin(\a)}
\pgfmathsetmacro\vy{1.4*pi*sqrt(1-.92^2)*cos(\a)}
\pgfmathsetmacro\ux{1.4*\speed*sin(\b)}
\pgfmathsetmacro\uy{1.4*(-\d*.92+\speed*sqrt(1-.92^2)*cos(\b))}
\draw[velocity,blue] (cylinder-x) -- ++({\arrowScale*\vx},{\arrowScale*\vy})
  node[below=7pt,labelbox,text=blue] {$v$};
\draw[velocity,green] (cylinder-y) -- ++({\arrowScale*\ux},{\arrowScale*\uy})
  node[above right,labelbox,text=green] {$u$};
\node[point,label={[labelbox]above left:$x$}] at (cylinder-x) {};
\node[point,fill=green,label={[labelbox,text=green]above right:$y$}] at (cylinder-y) {};
\node[point,label={[labelbox]below left:$z$}] at (cylinder-z) {};
\end{scope}
\end{tikzpicture}\hspace*{\fontdimen2\font}
\caption{Conjugate versus non-conjugate points.}
\label{fig:conjugacy}
\end{figure}
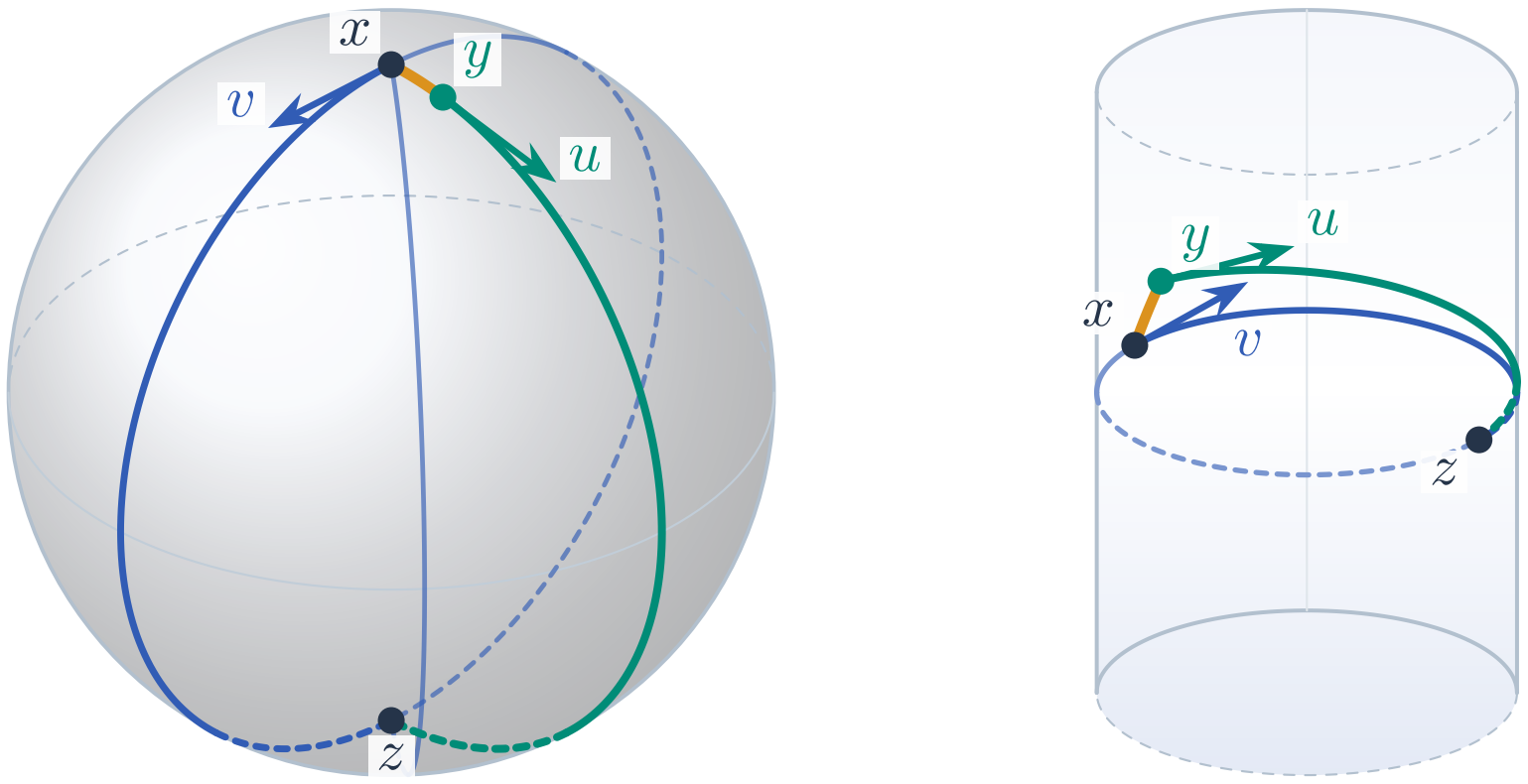

Figure~\ref{fig:conjugacy} illustrates how geodesics can be non-unique both at conjugate and at non-conjugate points.
On the sphere of radius $r_0$, the north pole $x$ reaches the south pole $z=\exp_x(v)$ for any $v$ with $\|v\|_2=\pi r_0$.
Since $d\exp_{x,v}$ is not invertible, $z$ is a conjugate point of $x$.
Fix a point $y\ne x$ close to $x$ and let $u$ be the initial velocity of the shorter arc from $y$ to $z$.
The longer arc also reaches $z$.
For any point $p\ne x$ on the short arc $xy$, $p$ and $z$ span the same plane through the origin.
Thus all geodesics from $p$ to $z$ lie on the same great circle.
Choose $v$ perpendicular to the arc $xy$ at $x$.
Then no continuous variation of $v$ along $xy$ keeps the endpoint at $z$, so the technique of Section \ref{sec:TV-proposal} does not apply.

On the cylinder, however, the two shortest geodesics from $x$ to $z$ have initial velocities $v_x=\pm v$.
Since the cylinder is intrinsically flat, $d\exp_{x,v_x}$ is invertible and $z$ is not a conjugate point of $x$.
Pick a point $y$ close to $x$.
For either choice of $v_x$, we can continuously vary $v_x$ along the short arc $xy$ while keeping the endpoint at $z$.

For large $v$ that exceeds the order of $K^{-\frac12}$, we show the probability is low and has no impact for controlling TV-distance since the testing function $h$ satisfies $\vecnorm{h}{\infty}\leq 1$. We leave the details of the proof to Section \ref{sec:TV-proposal}. 

Next, we show an lower bound for acceptance rate on $\cM$ globally in Lemma \ref{lem:acceptance_lower_bound}, which used the smoothness of target distribution in Assumption \ref{assump:density_regularity}. Meanwhile, we extend a coupling argument in \cite{andrieu_explicit_2024} to Fact \ref{fact:one-step-coupling} that circumvents the na\"ive use of triangle inequality.

\begin{lemma}[lower bound on the acceptance rate]\label{lem:acceptance_lower_bound}
Assume $f$ is $L$-smooth as in Assumption~\ref{assump:density_regularity}, and we set $r>0$ such that $\sqrt{L}r\leq \frac{1}{10}$ in Algorithm \ref{algo_geodesic_walk}, then at any $x\in\cM$ the acceptance rate $\alpha(x)=\Exs_{Z\sim \proposal_x} \brackets{\alpha(x,Z)}$  is lower bounded by 
\begin{equation*}
    \alpha(x)\geq 0.44 ,
\end{equation*}
where $\alpha(\cdot,\cdot):\cM\times \cM\to \real$ is defined to be $\alpha(x,z)=\min\braces{1,\frac{e^{-f(z)}}{e^{-f(x)}}}$. 
\end{lemma}

The proof of Lemma \ref{lem:acceptance_lower_bound} extends the proof of  Corollary 40 in \cite{andrieu_explicit_2024} to a general manifold $\cM$. It computes the Laplace transform of the squared norm as well as the symmetry of Gaussian distributions. For completeness, we leave the proof in Appendix \ref{appendix:acceptance_lower_bound}.

\begin{fact}[Lemma 19 in  \cite{andrieu_explicit_2024}]\label{fact:one-step-coupling}
Pick any $x,y\in \cM$, the transition overlaps can be bounded by
\begin{equation*}
\tvdist{\transition_x}{\transition_y}\leq \tvdist{\proposal_x}{\proposal_y}+1-\alpha_0,
\end{equation*}
where $\alpha_0$ denotes the minimum acceptance rate, that is 
\begin{equation*}
    \alpha_0\defn \min_{x\in \cM} \Exs_{Z\sim \proposal_x} \brackets{\alpha(x,Z)}
\end{equation*}
where $\alpha(x,z)\defn \min\braces{1,\frac{e^{-f(z)}}{e^{-f(x)}}}$.
\end{fact}
Fact \ref{fact:one-step-coupling} can be proved by following the coupling argument in \cite{andrieu_explicit_2024}, where the state space $\real^n$ is simply changed to a general manifold $\cM$.  So the proof is omitted in this paper.

The proof of Theorem \ref{th:mixing_under_warm} then follows the routines of dividing a set $A\subseteq \cM$ into subsets of good versus bad conductance once we have transition overlap and isoperimetric inequality. So we leave it to Appendix \ref{appendix:acceptance_lower_bound}.

\section{TV-distance between Proposals}\label{sec:TV-proposal}
The goal of Section \ref{sec:TV-proposal} is to prove Lemma \ref{lem:TV_proposal}, bounding the TV-distance between proposals $\proposal_x$ and $\proposal_y$ for close enough $x,y$. We divide the proof into three parts: Section \ref{subsec:notations_geodesics_variations} introduces necessary notions in differential geometry. Section \ref{subsec:smoothness_changes_coupled_velocities} bounds the rate at which the velocity $v$ changes with $x$, keeping $\exp_x(v)$ unchanged. Section \ref{subsec:smooth_truncation_Gaussian} shows the TV-distance between $\proposal_x$ and $\proposal_y$ by truncates the large $v$ in the Gaussian proposals, and shows it does not impact the TV-distance due to its low probability.  

\subsection{Notations for Geodesics and its Variations}\label{subsec:notations_geodesics_variations}

Given a curve $\gamma:I\to \cM$, we let $V(t)$ denote a vector field along $\gamma$, where $I\subseteq\real$ is an interval. The covariant derivative of $V$ along $\gamma$ is denoted by
\begin{equation*}
    \frac{D}{dt}V(t)\defn\nabla_{\dot\gamma(t)}V(t).
\end{equation*}
A vector field $V$ along $\gamma$ is \textit{parallel} if $\frac{D}{dt}V=0$.
Parallel transport from time $s$ to time $t$ along $\gamma$ is defined to be the linear map
\begin{equation*}
\PT{\gamma}{s}{t}:
    T_{\gamma(s)}\cM\longrightarrow T_{\gamma(t)}\cM
\end{equation*}
given by $\PT{\gamma}{s}{t}(v)=V(t)$, where $V(t)$ is  obtained by solving the differential equation 
\begin{equation*}
\begin{cases}
\frac{D}{d\tau}V(\tau)=0 \text{ for }\tau \in (s,t)\\
V(s)=v
\end{cases}.
\end{equation*}
The reader can check \cite[Theorem 4.32]{lee_introduction_2018} for the existence and uniqueness of parallel transports. Moreover, the parallel transport is an isometry, thus $\vecnormop{\Gamma^\gamma_{t\leftarrow s}}=1$.

When $\gamma:I_1\times I_2\to\cM$ is a two-parameter curve defined on $\cM$ for intervals $I_i\subseteq \real$ for $i=1,2$. We denote $\dot{\gamma}(s,t)\defn \frac{d}{dt}\gamma(s,t)$ for convinence. 

A geodesic is a curve $\gamma:I\to \cM$ satisfying $\frac{D}{dt}\dot\gamma(t)=0$. Metric compatibility in Eq.~\eqref{eq:Levi_Civita_property} shows that  a geodesic has
constant speed. Fix  $x,y\in \cM$ with $d(x,y)<\infty$, since we assume $\cM$ to be complete, by Rinow-Hopf theorem, there exists a minimizing geodesic $c(s)$ from $x$ to $y$. We denote $c'(s)\defn \frac{d}{ds}c(s)$. By rescaling, we assume $s$ ranges from $[0,d(x,y)]$, with $c(0)=x$ and $\vecnorm{c'(0)}{x}=1$.

For fixed geodesic $c$ connecting $x$ to $y$, we select an orthonormal basis $\braces{E_i(s)}_{i=1}^n$ that is parallel along $c:[0,d(x,y)]\to \cM$. In other words,
\begin{equation*}
    \angles{E_i(s),E_j(s)}_{c(s)}=\delta_j^i \text{ and }\frac{D}{ds}E_i(s)=\nabla_{c'(s)}E_i(s)=0.
\end{equation*}
This can be obtained by parallel transporting an orthonormal basis at $x$ along $c$. Given a Euclidean vector $v\in\real^n$, we define $E_s:\real^n\to T_{c(s)}\cM$ to be the linear map given by  
\begin{equation}\label{eq:E_s(v)_def}
    E_s(v)\defn \sum_{i=1}^n v_i E_i(s). 
\end{equation}
For $s\in[0,d(x,y)]$ and $v\in\real^n$, we define $\gamma:[0,d(x,y)]\times\real^n \to \cM$ to be
\begin{equation}\label{eq:F_s_v_def}
    F(s,v)\defn \exp_{c(s)}\parenth{E_s(v)}.
\end{equation}
We emphasize that $\exp_{c(s)}$ is defined on the whole tangent space $T_{c(s)}\cM$ due to completeness. We study the initial velocities $v(s)$ along $c(s)$ such that $F(s,v(s))=F(0,v)$. That is, $F(s,v(s))$ ends up at the same point.

\subsection{The Smoothness of Changes in Coupled Velocities}\label{subsec:smoothness_changes_coupled_velocities}

Assume that $v(s)$ defined along $c(s)$ satisfies $F(s,v(s))\equiv F(0,v(0))$. Differentiate Eq.\eqref{eq:F_s_v_def} with respect to $s$, and we have
\begin{equation*}
\frac{dv(s)}{ds}= -D_vF(s,v)^{-1}\partial_sF(s,v),
\end{equation*}
We would show in Lemma \ref{lem:H_s_bound} that for small velocity $v$, $D_vF(s,v)$ is invertible, and thus
\begin{equation}\label{eq:H_s(v)-def}
    H_s(v)\defn D_vF(s,v)^{-1}\partial_sF(s,v)
\end{equation}
is well defined. As a result, bounding the rate at which $v(s)$ changes along $c$ reduces to bounding the vector $H_s(v)$. The bounds of $H_s(v)$ and $D_vH_s(v)$ are summarized in Lemma~\ref{lem:H_s_bound} and Lemma~\ref{lem:D_v_H_s_bound}. 

\begin{lemma}\label{lem:H_s_bound}
Assume the manifold $(\cM,g)$ is complete and $\vecnormop{R}\leq K$. Let $v\in\real^n$ satisfy $K\enorm{v}^2\leq \frac14$, then the differential $D_v F(s,v): \real^n \to T_{F(s,v)}\cM$ is invertible. For $H_s(v)$ defined in Eq.\eqref{eq:H_s(v)-def}, we have
\begin{equation*}
    \enorm{H_s(v)}\leq \frac{6}{5}
\end{equation*}
\end{lemma}

\begin{lemma}\label{lem:D_v_H_s_bound}
Assume the manifold $(\cM,g)$ is complete, $\vecnormop{R}\leq K$ and $\vecnormop{\nabla R}\leq G$. Let $v\in\real^n$ satisfies $K\enorm{v}^2\leq \frac14$. For $H_s(v)$ defined in Eq.\eqref{eq:H_s(v)-def},  its differential with respect to $v$  satisfies
\begin{equation*}
\vecnormop{D_vH_s(v)}\leq 5K\enorm{v}+2G\enorm{v}^2.
\end{equation*}
\end{lemma}
We note that the requirement $\vecnormop{\nabla R}\leq G$ is only needed for Lemma \ref{lem:D_v_H_s_bound}, this is because $D_vF(s,v)$ and $\partial_s F(s,v)$ involves the Jacobi equations with Riemann curvature tensor $R$. Differentiating $D_vF(s,v)$ and $\partial_s F(s,v)$ further would also differentiate $R$.

In order to prove Lemma \ref{lem:H_s_bound} and Lemma \ref{lem:D_v_H_s_bound}, we note that $\partial_s F(s,v)$ and $D_v F(s,v)$ can be modelled as the solution at $t=1$ to certain Jacobi equations along geodesic $t\mapsto \exp_{c(s)}\parenth{tE_s(v)}$. This property is summarized as Lemma \ref{lem:differential_as_Jacobi_fields}. The solutions to Jacobi equations can be further reduced to matrix ODEs in Euclidean space, thus the bounds of matrix ODE in Lemma \ref{lem:matrix_ODE} would be helpful. We leave the proof of Lemma~\ref{lem:differential_as_Jacobi_fields} and Lemma~\ref{lem:matrix_ODE} to Appendix~\ref{appendix:proof_TV_proposal}.

\begin{lemma}\label{lem:differential_as_Jacobi_fields}
Assume the Riemannian manifold $(\cM,g)$ is complete, fix $x,y\in \cM$ such that $d(x,y)<\infty$. $c:[0,d(x,y)]\to \cM$ is a geodesic connecting $x$ to $y$. $E_s:\real^n\to T_{c(s)}\cM$ is the linear map given in Eq.\eqref{eq:E_s(v)_def}. We define $\gamma_v:[0,d(x,y)]\times [0,1]\to \cM$ to be the following family of geodesics:
\begin{equation*}
\gamma_v(s,t)\defn \exp_{c(s)}\parenth{tE_s(v)}.
\end{equation*}
then the differential of $F(s,v)$ defined by Eq.\eqref{eq:F_s_v_def} is the solutions to the Jacobi equations: $D_v F(s,v)[w]=J_v(s,1)$ 
\begin{equation}
D_v F(s,v)[w]=J_v(s,1),\quad \partial_s F(s,v)=I_v(s,1)
\end{equation}
where $J_v(s,\cdot)$ and $I_v(s,\cdot)$ are Jacobi fields along $\gamma_v(s,\cdot)$ satisfying
\begin{equation}\label{eq:Jacobi_eq_J}
\begin{cases}
\frac{D^2}{dt^2} J_v+R(J_v,\dot\gamma_v)\dot\gamma_v=0\\
J_v(s,0)=0\\
\frac{D}{dt}J_v(s,0)=E_s(w)
\end{cases},\quad
\begin{cases}
\frac{D^2}{dt^2} I_v+R(I_v,\dot\gamma_v)\dot\gamma_v=0\\
I_v(s,0)=c'(s)\\
\frac{D}{dt}I_v(s,0)=0
\end{cases},
\end{equation}
\end{lemma}

\begin{lemma}[Matrix ODE]\label{lem:matrix_ODE}
Assume $Q:[0,\infty) \to   \real^{n\times n}$ is a smooth matrix function with $\sup_{t\geq 0}\vecnormop{Q(t)}\leq \zeta$. let $A,B:[0,\infty)\to\real^{n\times n}$ be matrix-valued functions, then the following matrix ODE
\begin{equation*}
\begin{cases}
\ddot{A}(t)+Q(t)A(t)=0\\
A(0)=0\\
\dot{A}(0)=\Ind_n
\end{cases},
\begin{cases}
\ddot{B}(t)+Q(t)B(t)=0\\
B(0)=\Ind_n\\
\dot{B}(0)=0
\end{cases},
\end{equation*}
has unique solution $A(t),B(t)$. For $t\in (0,\frac{1}{2\sqrt{\zeta}}] $, we have $A(t)$ is invertible, and 
\begin{equation}\label{eq:matrix_ODE}
\vecnormop{A(t)}\leq \frac{24t}{23},\quad \vecnormop{A(t)^{-1}}\leq \frac{23}{22t},\quad \vecnormop{B(t)} \leq \frac{8}{7},
\end{equation}
Moreover, we have
\begin{equation*}
\vecnormop{A(t)^{-1}B(t)}\leq \frac{6}{5t}, \quad \vecnormop{\dot{A}(t)}\leq \frac{26}{23}.
\end{equation*}
\end{lemma}

Now we give the proofs of Lemma \ref{lem:H_s_bound} and Lemma \ref{lem:D_v_H_s_bound}.

\begin{proof}[Proof of Lemma \ref{lem:H_s_bound}]
We note that Eq.\eqref{eq:Jacobi_eq_J} can be converted to vector ODE in $\real^n$. Let $\braces{e_i(t)}_{i=1}^n$ denotes the orthonormal frame  along $\gamma_v(s,\cdot)$ obtained by parallel transporting $\braces{E_i(s)}_{i=1}^n$. Let $\tilJ(t)\in\real^n$ denotes the representation of $J(t)$ under $\braces{e_i(t)}_{i=1}^n$, that is, 
\begin{equation*}
\tilJ(t)_i\defn \angles{J(t),e_i(t)}_{\gamma(t)},
\end{equation*}
then Eq.\eqref{eq:Jacobi_eq_J} is equivalent to
\begin{equation}\label{eq:Jacobi_eq_J_euclid}
\begin{cases}
\frac{d^2}{dt^2}\tilJ(t)+\tilR_v(t)\tilJ(t)=0,\\
\tilJ(0)=0\\
\frac{d}{dt}\tilJ(0)=w
\end{cases},
\end{equation}
where $\tilR_v(t)\in\real^{n\times n}$ is a symmetric matrix function defined by
\begin{equation*}
\tilR_v(t)_{ij}\defn \angles{R(e_i(t),\dot{\gamma}(t))\dot{\gamma}(t),e_j(t)}.
\end{equation*}
We also note that 
\begin{equation*}
\begin{aligned}
\vecnormop{\tilR_v(t)}&=\max_{\eta:\vecnorm{\eta}{}=1} \abss{\angles{R(\eta,\dot{\gamma}(t))\dot{\gamma}(t),\eta}}\overset{(i)}\leq \max_{\eta:\vecnorm{\eta}{}=1}K \vecnorm{\eta}{\gamma(t)}^2 \vecnorm{\dot{\gamma}(t)}{\gamma(t)}^2\overset{(ii)}= K\vecnorm{v}2^2\leq \frac14,
\end{aligned}
\end{equation*}
where inequality $(i)$ holds since we assumed $\vecnormop{R}\leq K$, and equation $(ii)$ holds since $\gamma(t)$ is a geodesic, thus having a constant velocity.  

It is easy to verify that the solution $\tilJ(t)$ can be represented by $\tilJ(t)=A_v(t)w$ where $A_v(t)$ is the matrix-valued function defined in Lemma \ref{lem:matrix_ODE} with $Q(t)\defn \tilR_v(t)$ and $\zeta=\frac14$. 

Moreover, by Lemma \ref{lem:matrix_ODE}, $A_v(1)$ is invertible. Since $\tilJ(1)=A_v(1)w$ and we also have 
\begin{equation*}
D_vF(s,v)[w]=d\exp_{c(s),E_s(v)}(E_s(w))=J(1),
\end{equation*}
we conclude that $D_vF(s,v)$ is an invertible linear map.

Following the same reasoning, the second equation in Eq.\eqref{eq:Jacobi_eq_J} can be converted to vector ODE in $\real^n$:
\begin{equation}\label{eq:Jacobi_eq_I_euclid}
\begin{cases}
\frac{d^2}{dt^2} \tilI(t)+\tilR_v(t)\tilI(t)=0\\
\tilI(0)=\widetilde{c'(s)}\\
\frac{d}{dt}\tilI(0)=0
\end{cases},
\end{equation}
where we use $\widetilde{c'(s)}\in\real^n$ to denote the representation of $c'(s)$ under $\braces{E_i(s)}_{i=1}^n$. We let $B_v(t)$ denotes the solution in Lemma \ref{lem:matrix_ODE} with $Q(t)=\tilR_v(t)$ and $\zeta=\frac14$, it is easy to verify that $\tilI(t)=B_v(t)\widetilde{c'(s)}$ is the solution to Eq.\eqref{eq:Jacobi_eq_I_euclid}.

As a result we have 
\begin{equation}\label{eq:H_s(v)_represent}
H_s(v)=\parenth{D_vF(s,v)}^{-1}\partial_s F(s,v)=A_v(1)^{-1}B_v(1)\widetilde{c'(s)},    
\end{equation}
so we use Lemma \ref{lem:matrix_ODE} and the fact $\vecnorm{c'(s)}{}\equiv 1$, 
\begin{equation*}
\enorm{H_s(v)}\leq \vecnormop{A_v(1)^{-1}B_v(1)}\vecnorm{c'(s)}{c(s)}\leq \frac{6}{5}.
\end{equation*}
\end{proof}

\begin{proof}[Proof of Lemma \ref{lem:D_v_H_s_bound}]

Let $U_v(t)$ denote the following matrix function
\begin{equation*}
    U_v(t)\defn B_v(t)-A_v(t)A_v(1)^{-1}B_v(1).
\end{equation*}
It is easy to verify that $U_v(t)$ is the solution to following matrix ODE:
\begin{equation}\label{eq:U(t)_matrix_ODE}
\begin{cases}
\ddot{U}_v(t)+\tilR_v(t)U_v(t)=0\\
U_v(0)=\Ind_n,\,U_v(1)=0
\end{cases}.
\end{equation}
Fix direction $w\in\real^n$, we define $V(t)$ to be the matrix-valued function $V(t)\defn D_vU_v(t)[w]$. It satisfies the following matrix ODE
\begin{equation}\label{eq:V(t)_matrix_ODE}
\begin{cases}
\ddot{V}(t)+\tilR_v(t)V(t)+\parenth{D_v\tilR_v(t)[w]}U_v(t)=0\\
V(0)=V(1)=0
\end{cases},
\end{equation}
where the boundary condition is obtained by inserting the boundary values of $A_v$ and $B_v$. Moreover, we have
\begin{equation*}
    \dot{V}(t)=D_v\braces{\dot{B}_v(t)-\dot{A_v}(t)A_v(1)^{-1}{B}_v(1)}[w],
\end{equation*}
inserting $t=0$ and $t=1$ with the boundary conditions of $\dot{A}_v$ and $\dot{B}_v$, we have
\begin{equation*}
\dot{V}(0)=-D_v\braces{A_v(1)^{-1}B_v(1)}[w].
\end{equation*}
Moreover, we note that 
\begin{equation}\label{eq:UV-VU}
\frac{d}{dt}\braces{U_v\tp\dot{V}-\dot{U}_v\tp V}=U_v\tp \ddot{V}
-\ddot{U}_v\tp V=-U_v\tp \parenth{D_v\tilR_v[w]} U_v,
\end{equation}
where the last equation holds by inserting Eq.\eqref{eq:U(t)_matrix_ODE} and Eq.\eqref{eq:V(t)_matrix_ODE}.
Moreover,  we have
\begin{equation*}
    \braces{U_v\tp \dot{V}-\dot{U}_v\tp V}\big|_{t=0}=-D_v\braces{A_v(1)^{-1}B_v(1)},\quad 
     \braces{U_v\tp \dot{V}-\dot{U}_v\tp V}\big|_{t=1}=0.
\end{equation*}
As a result, integrate Eq.\eqref{eq:UV-VU}, and we have
\begin{equation}\label{eq:D_v_H_v_represen}
\enorm{D_v\braces{H_s(v)}[w]}\overset{(i)}\leq\vecnormop{D_v\braces{A_v(1)^{-1}B_v(1)}[w]}\leq \int_0^1  \vecnormop{D_v\tilR_v[w](t)} \vecnormop{U_v(t)}^2 dt,
\end{equation}
where inequality $(i)$ holds by the representation of $H_s(v)$ in Eq.\eqref{eq:H_s(v)_represent} as well as $\vecnorm{c'(s)}{}=1$. Thus the task of bounding $D_v\braces{H_s(v)}$ reduces to bound the operator norms of $U_v(t)$ as well as $D_v\tilR_v[w]$. We do them separately.  

\paragraph{Bound of ${U_v(t)}$.}

Let $W_v$ be the solution to the matrix-valued ODE
\begin{equation*}
\begin{cases}
\ddot{W}_v(t)+\tilR_v(1-t)W_v(t)=0\\
W_v(0)=0,\quad \dot{W}_v(0)=\Ind_n
\end{cases}.
\end{equation*}
It is easy to verify that $U_v(t)\defn W_v(1-t)W_v(1)^{-1}$ is the solution to Eq.\eqref{eq:U(t)_matrix_ODE}. Since $\vecnormop{\tilR_v(1-t)}\leq \frac14$ we can apply the bounds in Lemma \ref{lem:matrix_ODE}, and we have
\begin{equation}\label{eq:U_v(t)_bound}
\vecnormop{U_v(t)}\leq\vecnormop{W_v(1-t)}\vecnormop{W_v(1)^{-1}}\leq \frac{24}{23}\cdot\frac{23}{22}=\frac{12}{11}. 
\end{equation}

\paragraph{Bound of ${D_v\tilR_v(t)[w]}$.} 
Since $s$ is fixed, we write $\gamma_v(t)\defn \gamma_v(s,t)$ for convenience. Given any fixed $\tilxi\in\real^n$, let $\xi=E_s\tilxi$, then 
\begin{equation}\label{eq:D_v_tilR}
\begin{aligned}
\tilxi\tp \braces{D_v\tilR(t)[w]}\tilxi=&D_v\angles{R\parenth{Z(t),\dot{\gamma_v}(t)}\dot{\gamma_v}(t),Z(t)}[w]\\
=&{2\angles{R(P(t),\dot{\gamma_v}(t))\dot{\gamma_v}(t),Z(t)}}+ {2\angles{R(Z(t),D_v\dot{\gamma_v}(t)[w])\dot{\gamma_v}(t),Z(t)}}+\\
&\angles{\parenth{\nabla_{J(t)} R}\parenth{Z(t),\dot{\gamma_v}(t)}\dot{\gamma_v}(t),Z(t)},
\end{aligned}
\end{equation}
where we let $Z(t)\defn {\PT{\gamma_v}{0}{t}\xi}$, $P(t)\defn D_v\parenth{\PT{\gamma_v}{0}{t}\xi}[w]$ and $J(t)= D_v\parenth{\gamma_v(t)}[w]$, all of which are vector fields along $\gamma_v(t)$. We first note that due to torsion-freeness, 
\begin{equation*}
D_v\braces{\dot{\gamma_v}(t)}=D_v\braces{\dot{\gamma_v}(t)}[w]=\frac{D}{dt}\braces{D_v\gamma_v(t)[w]}=\frac{D}{dt}J(t),
\end{equation*}
Following Eq.\eqref{eq:Jacobi_eq_J_euclid}, $J(t)$ has representation $A(t)w$ under an orthonormal frame along $\gamma_v(s,\cdot)$, with $A(t)$ satisfying matrix ODE in Lemma \ref{lem:matrix_ODE}.  As a result, $\frac{D}{dt}J(t)$ has representation $\dot{A}(t)w$, and by Lemma \ref{lem:matrix_ODE} we have 
\begin{equation}\label{eq:D_v_partial_t_gamma_v_bound}
    \vecnorm{D_v\braces{\dot{\gamma_v}}[w]}{}\leq \enorm{\dot A(t)w}\leq \frac{26}{23}\enorm{w}.
\end{equation}
Next, we continue to bound $P(t)$, the derivative of parallel transport with respect to $v$. Similarly by torsion-freeness, it is easy to verify that 
\begin{equation*}
\begin{aligned}
\frac{D}{dt}P(t)&=D_v\braces{\frac{D}{dt}Z(t)}[w]+R\parenth{\dot{\gamma}_v(t),J(t)} Z(t)\\
&=R\parenth{\dot{\gamma}_v(t),J(t)} Z(t),
\end{aligned}
\end{equation*}
where the last equation holds since $Z(t)=\PT{\gamma_v}{0}{t}\chi$ has zero covariant derivative along $\gamma_v$. So we have
\begin{equation}\label{eq:P(t)_bound}
\begin{aligned}
\vecnorm{P(t)}{}&\leq \int_0^t\vecnorm{\frac{D}{d\tau}P(\tau)}{}d\tau \overset{(i)}\leq\int_0^t K \vecnorm{J(\tau)}{}\enorm{v}\vecnorm{\chi}{c(s)} d\tau\\
&\overset{(ii)}= \int_0^t K \vecnorm{A(\tau)w}{2}\enorm{v}\vecnorm{\chi}{c(s)} d\tau
\overset{(iii)}\leq \frac{12t^2}{23}K \enorm{w}\enorm{v}\vecnorm{\chi}{c(s)}
\end{aligned}
\end{equation}
where inequality $(i)$ holds since $\gamma_v(\cdot)$ is a geodesic which preserves the velocity, equation $(ii)$ holds by inserting the representation of $J(\tau)$ in Eq.\eqref{eq:Jacobi_eq_J_euclid}, and inequality $(iii)$ holds by inserting the bound of $\vecnormop{A(t)}$ in Lemma \ref{lem:matrix_ODE}.  

Now in Eq.\eqref{eq:D_v_tilR}, insert the bounds for $P(t)$ in Eq.\eqref{eq:P(t)_bound} and $D_v\braces{\dot{\gamma}_v}[w]$ in Eq.\eqref{eq:D_v_partial_t_gamma_v_bound}, and we have
\begin{equation*}
\begin{aligned}
\sup_{\tilxi:\enorm{\tilxi}=1}\abss{\tilxi\tp {D_v\tilR_v(t)[w]}\tilxi}&\leq {{{\frac{24t^2}{23}K^2\enorm{w}}\enorm{v}^3}+{K\frac{52}{23}\enorm{w}\enorm{v}}+{G{\enorm{v}^2}}\vecnorm{J(t)}{}}\\
&\leq  {\frac{58}{23} K\enorm{w}\enorm{v} + \frac{24t}{23} G \enorm{w}\enorm{v}^2}\\
\end{aligned}
\end{equation*}
where the last inequality holds since $K\enorm{v}^2\leq\frac14$ and 
$\vecnorm{J(t)}{}=\enorm{A(t)w}\leq \frac{24t}{23}\enorm{w}$. So we conclude that 
\begin{equation}\label{eq:R(t)_op_norm_bound}
\vecnormop{D_v\tilR_v(t)[w]}\leq \frac{58}{23} K\enorm{w}\enorm{v} + \frac{24t}{23} G{\enorm{v}^2} \cdot\enorm{w}. 
\end{equation}
\paragraph{Conclusion.}
Finally, we insert the bound of $U_v(t)$ in Eq.\eqref{eq:U_v(t)_bound} and the bound of ${D_v\tilR(t)[w]}$ in Eq.\eqref{eq:R(t)_op_norm_bound} back into Eq.\eqref{eq:D_v_H_v_represen}, we have
\begin{equation*}
\begin{aligned}
\enorm{D_v\braces{H_s(v)}[w]}&\leq \parenth{\frac{12}{11}}^2\int_0^1  \parenth{\frac{58}{23} K\enorm{w}\enorm{v} + \frac{24t}{23} G{\enorm{v}^2} \cdot\enorm{w} } dt\\
&\leq 5K\enorm{v}\enorm{w}+2G\enorm{v}^2\enorm{w}.
\end{aligned}
\end{equation*}
So Lemma \ref{lem:D_v_H_s_bound} is proved since $w\in\real^n$ is arbitrary. 
\end{proof}

\subsection{Smooth Truncation of Gaussian Distributions}\label{subsec:smooth_truncation_Gaussian}

In this section, we prove Lemma \ref{lem:TV_proposal} via its functional form 
\begin{equation}\label{eq:tv_dist_functional_form}
\tvdist{\proposal_x}{\proposal_y}= \frac12\sup_{h:\vecnorm{h}{\infty}\leq 1}{\int_{\cM} h(d\proposal_x-d\proposal_y)}.
\end{equation}
For Borel probability measures on $(\cM,g)$, the TV-distance in Eq.\eqref{eq:tv_dist_functional_form} can be approximated by smooth and compactly supported functions. We summarize this as Lemma \ref{lem:tv_dist_approx_smooth} and provide its proof in Appendix \ref{proof:approx_TV_dist}. 

Given two points $x,y\in \cM$, let $c(s)$ denote the unit-speed geodesic connecting $x$ to $y$. Fix $s\in [0,d(x,y)]$, let $F_s$ denote the mapping $v\mapsto F(s,v)$ as in Eq.\eqref{eq:F_s_v_def}, then $\proposal_{c(s)}$ is the pushforward of the Gaussian measure  $\Normal(0,\frac{r^2}{n}\Ind_n)$ under $F_s$.  To use the smoothness of changing velocity field in Lemma \ref{lem:H_s_bound} and Lemma \ref{lem:D_v_H_s_bound}, we need to restrict to those velocities satisfying $K\enorm{v}^2\leq 1/4$, thus we decompose $\proposal_{c(s)}$ into two parts $\proposal_{c(s)} =\nu_s+\rho_s$. 

$\nu_s$  denotes those $v$ such that $\enorm{v}\leq Cr$ for a fixed constant $C$, which is of high probability due to Gaussian concentration. Lemma \ref{lem:deri_s_int_h} derives a bound for the derivative of $\nu_s$, which can be integrated to obtain the change from $\nu_x$ to $\nu_y$. $\rho_s$ denotes those $v$ with larger norms, which can be safely discarded due to its low probability.

To maintain differentiability, we introduce the smoothed version of indicator function in Lemma \ref{lem:smooth_bump}. This is standard smooth-cutoff construction (see for example \cite[Chapter 4.2]{han_elliptic_2000}), thus we omit its proof in this paper.  

\begin{lemma}[Smooth Bump Function]\label{lem:smooth_bump}
Fix any $r>0$, there exists a $C^\infty$ function $\chi:\real^n\to [0,1]$ such that 
\begin{equation*}
\begin{cases}
\chi(v)=1\text{ for any }\enorm{v}\leq 4r\\
\chi(v)=0\text{ for any }\enorm{v}\geq 5r\\
\enorm{\nabla \chi}\leq \frac{2}{r}\cdot\Ind_{\braces{\enorm{v}>4r}}
\end{cases}
\end{equation*}
\end{lemma}
Let $p_r$ denote the density function of $\Normal(0,\frac{r^2}{n}\Ind_n)$ and let $\chi$ be the smooth bump function in Lemma \ref{lem:smooth_bump}. Define two measures $\nu_s,\rho_s$ on $\cM$ by 
\begin{equation}\label{eq:nu_s_rho_s_def}
\begin{cases}
\nu_s\defn (F_s)_\# (\chi\cdot p_r)\\
\rho_s\defn (F_s)_\# (\parenth{1-\chi}\cdot p_r)
\end{cases}.
\end{equation}

We first show that the rate of change of $\int_\cM h d\nu_s$ with respect to $s$ in Lemma~\ref{lem:deri_s_int_h}. In the proof of Lemma \ref{lem:deri_s_int_h}, where Gaussian integration by parts is used thus we limit the upper bound in Lemma \ref{lem:deri_s_int_h} to scale as $\sqrt{n}$.

\begin{lemma}\label{lem:deri_s_int_h}
Let $(\cM,g)$ be a complete Riemannian manifold satisfies Assumption \ref{assump:manifold_regularity}. 
Let $h\in C_c^\infty(\cM)$ be any smooth function with compact support and $|h(x)|\leq 1 ,\forall x\in\cM$.  Fix $x\in \cM$ and let $c(s)$ denotes a unit-speed geodesic starting from $c(0)=x$. Let $\nu_s$ denotes the measure defined in Eq.\eqref{eq:nu_s_rho_s_def} with $\sqrt{K}r\leq \frac{1}{10}$, then $\int_{\cM} hd\nu_s $ is differentible in $s$. Moreover,
\begin{equation*}
\abss{\frac{d}{ds}\int_{\cM} hd\nu_s} \leq \braces{ 75K^2  r^2+ 36G^2{r^4}  + \frac{20}{r^2}}^{\frac12}\sqrt{n},
\end{equation*}
\end{lemma}

\begin{proof}[Proof of Lemma \ref{lem:deri_s_int_h}]
By definition, we have 
\begin{equation*}
\int_\cM h d\nu_s= \int_{v\in\real^n}  h(F_s(v))\chi(v)p_r(v)dv.
\end{equation*}    
We first note that
\begin{equation*}
\begin{aligned}
\abss{\frac{d}{ds}\braces{h(F_s(v))\chi(v)p_r(v)}}
&\leq \vecnorm{\nabla h}{\infty}\cdot \vecnorm{\partial_s F_s(v)}{F_s(v)} \cdot \chi(v)p_r(v)\leq\frac87 \vecnorm{\nabla h}{\infty} \chi(v) p_r(v),
\end{aligned}
\end{equation*}
where the upper bound of $\vecnorm{\partial_s F_s(v)}{F_s(v)}$ holds for nonzero $\chi(v)$ by the proof of Lemma \ref{lem:H_s_bound}, and $\vecnorm{\nabla h}{\infty}$ is finite since $h$ has compact support on $\cM$. By dominated convergence theorem, the derivative of $\int_{\cM}hd\nu_s$ can be computed by
\begin{equation*}
\begin{aligned}
\frac{d}{ds}\int_\cM hd\nu_s &=\int_\cM \frac{d}{ds} hd\nu_s
=\int_{\real^n} D_v\parenth{h\circ F_s(v)}\cdot H_s(v)\chi(v)p_r(v)dv\\
&= -\int_{\real^n} h\circ F_s(v) \cdot 
\delta_r\parenth{H_s(v)\chi(v)}p_r(v)dv,
\end{aligned}
\end{equation*}
where $\delta_r$ denotes Gaussian divergence operator.
We define $U_s(v)\defn H_s(v)\chi(v)$ for $\vecnorm{v}{}\leq 5r$ and $U_s(v)\defn 0$ otherwise. Then the Gaussian divergence $\delta_r$ has expression:
\begin{equation*}
\delta_r (U_s(v))=\diverge_v(U_s(v))-\frac{n}{r^2}v\cdot U_s(v). 
\end{equation*}
So we have:
\begin{equation}\label{eq:deri_s_TV}
\begin{aligned}
\abss{\frac{d}{ds}\int_{\cM} hd\nu_s} &\overset{(i)}\leq  \int_{\real^n}  \abss{\delta_r(U_s(v))}p_r(v)dv\leq \braces{\int_{\real^n}  \parenth{\delta_v(U_s(v))}^2p_r(v)dv}^{\frac12},
\end{aligned}
\end{equation}
where inequality $(i)$ follows from  $\vecnorm{h}{\infty}\leq 1$, and the next is Cauchy-Schwarz inequality.  We note that $U(s)=H_s(v)\chi(v)$ with $\chi(v)\in [0,1]$, thus
\begin{equation}\label{eq:Dv_U_s(v)_F_bound}
\begin{aligned}
\vecnorm{D_v U_s(v)}F^2&\leq n\braces{\chi(v)\vecnormop{D_vH_s(v)}+\enorm{D_v\chi(v)}\enorm{H_s(v)}}^2\\
&\leq n \braces{5K\enorm{v}+2G\enorm{v}^2+\frac{12}{5r}}^2,
\end{aligned}
\end{equation}
where the last inequality holds since $\chi(v)\in [0,1]$ and is only non-zero in $\braces{\enorm{v}\leq 5r}$, and we assumed $\sqrt{K}r\leq \frac{1}{10}$, thus the bounds of $\enorm{H_s(v)}$ and $\vecnormop{D_vH_s(v)}$ in Lemma \ref{lem:H_s_bound} and Lemma~\ref{lem:D_v_H_s_bound} can be applied. So we have
\begin{equation*}
\begin{aligned}
\int_{\real^n}  \parenth{\delta_v(U_s(v))}^2p_r(v)dv
&\overset{(i)}=\int_{\real^n} \big[\frac{n}{r^2}\enorm{U_s(v)}^2+
\trace\parenth{D_vU_s(v)^2}\big] p_r(v)dv \\
&\leq \int_{\real^n} \big[\frac{n}{r^2}\enorm{U_s(v)}^2+
\vecnorm{D_vU_s(v)}{F}^2\big] p_r(v)dv\\
&\overset{(ii)}\leq \int_{\real^n}n\brackets{\frac{1}{r^2}\abss{\frac65}^2+ {75K^2\enorm{v}^2+12G^2\enorm{v}^4+\frac{432}{25r^2}}}p_r(v)dv\\
&=75K^2 n r^2+ 12G^2{r^4(n+2)}  + \frac{468n}{25r^2},
\end{aligned}
\end{equation*}
where equation $(i)$ follows from Gaussian integration by part, also listed as \cite[Proposition 1.3.1]{noauthor_malliavin_2006}. Inequality $(ii)$ holds due to Eq.\eqref{eq:Dv_U_s(v)_F_bound} as well as the fact $(a+b+c)^2\leq 3a^2+3b^2+3c^2$, and the last equation holds by inserting $\Exs{\enorm{v}^2}$ and $\Exs{\enorm{v}^4}$ explicitly. As a result, inserting this bound into Eq.\eqref{eq:deri_s_TV},
\begin{equation*}
\abss{\frac{d}{ds}\int_{\cM} hd\nu_s} \leq \braces{ 75K^2  r^2+ 36G^2{r^4}  + \frac{20}{r^2}}^{\frac12}\sqrt{n}.
\end{equation*}
\end{proof}

\begin{proof}[Proof of Lemma \ref{lem:TV_proposal}]
Let $c(s)$ denotes unit-speed geodesic from $c(0)=x$ and $c(d(x,y))=y$.
Let $\nu_s,\rho_s$ be the measures defined in Eq.\eqref{eq:nu_s_rho_s_def}, and let  $\nu_x, \nu_y$ denotes $\nu_s$ when $s=0$ and $s=d(x,y)$ respectively, let $\rho_x, \rho_y$ denotes $\rho_s$ when $s=0,s=d(x,y)$. We have
\begin{equation*}
\begin{aligned}
\int_\cM h d\proposal_y -\int_{\cM}h d\proposal_x&= \int_\cM h \parenth{d\rho_y+d\nu_y}-\int_\cM h \parenth{d\rho_x+d\nu_x}\\
&=\int_0^{d(x,y)}\frac{d}{ds}{\int_\cM h d\nu_s} ds +\int_\cM h d\rho_y-\int_\cM h d\rho_x\\
&\leq d(x,y)\sup_{s\in [0,d(x,y)]} \abss{\frac{d}{ds}{\int_\cM h d\nu_s}}+ \rho_y(\cM)+\rho_x(\cM)
\end{aligned}
\end{equation*}
where the last inequality holds because $\abss{h}\leq 1$. $\rho_x(\cM)$ and $\rho_y(\cM)$ can be controlled by
\begin{equation*}
\rho_s(\cM)=\int_{v\in\real^n} \parenth{1-\chi(v)}p_r(v)dv\leq \Prob_{v\sim \Normal(0,\frac{r^2}{n}\Ind_n)}\braces{\enorm{v}>4r}\overset{(i)}\leq  e^{-5n},
\end{equation*}
where inequality $(i)$ is the tail bound for $\chi^2(n)$ is standard concentration for $\chi^2$-distributions, see \cite[Lemma 1]{laurent_adaptive_2000}. Thus we have
\begin{equation}\label{eq:h_proposal_diff}
\begin{aligned}
\int_\cM h d\proposal_y -\int_{\cM}h d\proposal_x
&\leq 2e^{-5}+d(x,y)\sup_{s\in [0,d(x,y)]} \abss{\frac{d}{ds}{\int_\cM h d\nu_s}}\\
&\overset{(i)}\leq 2e^{-5}+\frac{1}{25}\braces{\frac{75}{10^4}+\frac{36}{10^6}+20}^{\frac12}\leq \frac15,\\
\end{aligned}
\end{equation}
where inequality $(i)$ holds by inserting  $d(x,y)\leq \frac{r}{25\sqrt{n}}$, $\max\braces{K^{1/2},G^{1/3}}r\leq \frac{1}{10}$, and the bound in Lemma~\ref{lem:deri_s_int_h}.

Since $(\cM,g)$ is a locally compact and Hausdorff topological space, it is standard to show that the supremum in Eq.\eqref{eq:tv_dist_functional_form} can be approximated by $h\in C_c^\infty(\cM)$ with $\vecnorm{h}{\infty}\leq 1$. We leave this as Lemma \ref{lem:tv_dist_approx_smooth} in Appendix \ref{appendix:proof_TV_proposal}. As a result, Eq.\eqref{eq:h_proposal_diff} implies
\begin{equation*}
    \tvdist{\proposal_x}{\proposal_y}= \frac12\sup_{h\in C^\infty_c(\cM):\vecnorm{h}{\infty}\leq 1}\abss{\int_{\cM} h(d\proposal_x-d\proposal_y)}\leq \frac1{10}.
\end{equation*}
\end{proof}

\section{Acknowledgement}
MJ would like to thank Yuansi Chen for numerous insightful discussions on the topic in this paper. 

In this article, the topics and purposes are set by the authors. We used AI tools in this work to prove necessary lemmas, primarily ChatGPT-5.6 Sol Ultra and 6 Astra Ultra. In particular, the main technical contribution as Lemma \ref{lem:TV_proposal} is suggested by authors, while the proof construction and details are obtained by ChatGPT. We check and interprete all the proofs in this paper and all errors are ours. 

MJ is partially supported by SNSF Project funding 10009286.

\bibliographystyle{alpha}
\bibliography{ref}
\newpage
\appendix
\section{Stationary Distributions for Geodesic Walk Metropolis}\label{appendix:stationary}
Let $\pi$ denote the target distribution in Eq.\eqref{eq:target}.
By \cite[Application~I-1-4]{sunada1984geodesic},
applied to the trivial real line bundle with its trivial connection
and with $\tau=\sigma^2$, the Gaussian geodesic proposal operator
\begin{equation*}
  (Qh)(x)
  \defn\int_{T_x\cM}h(\exp_xv)\,\gamma_x(dv)
  =\int_{\cM}h(z)\,\proposal_x(dz)
\end{equation*}
is self-adjoint on $L^2(\vol_g)$.
Testing self-adjointness on indicators of finite-volume Borel sets,
and then using monotone convergence, gives
\begin{equation*}
\vol_g(dx)\,\proposal_x(dz)=\vol_g(dz)\,\proposal_z(dx)
\end{equation*}
as measures on $\cM\times\cM$.

The acceptance probability
$\alpha(x,z)=\min\{1,e^{f(x)-f(z)}\}$ therefore satisfies
\begin{align*}
  \pi(dx)\,\proposal_x(dz)\,\alpha(x,z)
  &= Z^{-1}\min\{e^{-f(x)},e^{-f(z)}\}
     \,\vol_g(dx)\,\proposal_x(dz)\\
  &= \pi(dz)\,\proposal_z(dx)\,\alpha(z,x).
\end{align*}
Thus the accepted-proposal measure is symmetric.
The rejection measure is supported on the diagonal and is also
symmetric. This is the Metropolis--Hastings detailed-balance
argument of \cite[Theorem~2]{tierney1998note}, yielding
\begin{equation*}
\pi(dx)\,\transition_x(dz)=\pi(dz)\,\transition_z(dx).
\end{equation*}
Integrating over $\cM\times B$, for any Borel set $B$, gives
\begin{equation*}
\int_{\cM}\transition_x(B)\,\pi(dx)=\int_B\transition_z(\cM)\,\pi(dz)=\pi(B).
\end{equation*}
Hence $\pi$ is reversible and stationary.

\section{Bounding TV-distances between Proposals}\label{appendix:proof_TV_proposal}

Now we provide the proofs of Lemma \ref{lem:differential_as_Jacobi_fields} and Lemma \ref{lem:matrix_ODE}. In the proof of Lemma \ref{lem:differential_as_Jacobi_fields}, we use the following convenient Fact \ref{fact:dexp_as_Jacobi_Fields} to represent the differential of exponential map as the solution to certain Jacobi Equation along the geodesic.

\begin{fact}[{\cite[Proposition 10.10]{lee_introduction_2018}}]\label{fact:dexp_as_Jacobi_Fields}
Fix $x\in \cM$ and $v\in T_x\cM$, denote $z\defn\exp_x(v)$, then the curve $\gamma$ defined by $\gamma(t)=\exp_x(tv)$ is the geodesic starting from $\gamma(0)=x$, ending at $\gamma(1)=z$. Assume $J(t)\in T_{\gamma(t)}\cM$ is the solution to the Jacobi equation along $\gamma$:
\begin{equation}\label{eq:Jacobi_Exp}
\begin{cases}
{\frac{D^2}{dt^2}J}+ R(J(t),\dot\gamma(t))\dot{\gamma}(t)=0\\
J(0)=0\\
\frac{D}{dt}J(0)=w
\end{cases},
\end{equation}
then we have $d\exp_{x,v}( w)=J(1)$. 
\end{fact}

\begin{proof}[Proof of Lemma \ref{lem:differential_as_Jacobi_fields}]

The existence and uniqueness of Eq.\eqref{eq:Jacobi_eq_J} is proved in \cite[Proposition 10.2]{lee_introduction_2018}. We note that $\gamma_v(s,1)=F(s,v)$. The differential $D_vF(s,v)$ is a linear map from $T_v\real^n \equiv \real^n$ to $T_{F(s,v)}\cM$. Moreover, by chain rule,
\begin{equation*}
D_vF(s,v)[w] =d\exp_{c(s),E_s(v)}\parenth{E_s(w)} \text{ for every }w\in\real^n.
\end{equation*}
By Fact \ref{fact:dexp_as_Jacobi_Fields}, we have  $D_vF(s,v)[w]=J_v(s,1)$, where $J_v(s,\cdot)$ along $\gamma_v(s,\cdot)$ satisfies
\begin{equation*}
\begin{cases}
\frac{D^2}{dt^2} J_v(s,t)+R(J_v(s,t),\dot\gamma_v(s,t))\dot\gamma_v(s,t)=0\\
J_v(s,0)=0\\
\frac{D}{dt}J_v(s,0)=E_s(w)
\end{cases}.
\end{equation*}

In order to study $\partial_s F(s,v)$, we define $I_v(s,t)\defn \partial_s \gamma_v(s,t)$, then $I_v(s,\cdot)$ is a vector field along $\gamma_v(s,\cdot)$ and $\partial_s F(s,v)=I_v(s,1)$. Moreover, we have
\begin{equation*}
\frac{D}{dt}I_v(s,t)=\frac{D}{dt}\partial_s \gamma_v(s,t)=\frac{D}{ds}\partial_t \gamma_v(s,t),
\end{equation*}
where the last equation holds by  the Riemannian connection $\nabla$ being torsion-free. Inserting $t=0$, $\frac{D}{dt}I_v(s,0)=\frac{D}{ds}\partial_t \gamma_v(s,0)=0$. Taking derivative with respect to $t$, we have
\begin{equation*}
\begin{aligned}
 \frac{D^2}{dt^2} I_v(s,t)&= \frac{D}{dt}\frac{D}{ds}\partial_t\gamma_v(s,t) \\
 &\overset{(i)}= \frac{D}{ds}\frac{D}{dt}\partial_t\gamma_v(s,t)+R\parenth{\partial_t \gamma_v(s,t),\partial_s\gamma_v(s,t)}\partial_t\gamma_v(s,t)\\
 &\overset{(ii)}=R\parenth{\partial_t \gamma_v(s,t),\partial_s\gamma_v(s,t)}\partial_t\gamma_v(s,t),
\end{aligned}
\end{equation*}
where equation $(i)$ holds since $[\partial_t,\partial_s]=0$, and equation $(ii)$ holds since $\gamma_v(s,\cdot)$ is a geodesic, thus $\frac{D}{dt}\partial_t\gamma_v(s,t)=0$. So $I_v(s,\cdot)$ is a Jacobi field along $\gamma_v(s,\cdot)$ satisfying

\begin{equation*}
\begin{cases}
\frac{D^2}{dt^2} I_v(s,t)+R(I_v(s,t),\dot\gamma_v(s,t))\dot\gamma_v(s,t)=0\\
I_v(s,0)=c'(s)\\
\frac{D}{dt}I_v(s,0)=0
\end{cases},
\end{equation*}
where the initial conditions can be verified by $I_v(s,0)=\partial_s \gamma_v(s,0)=c'(s)$. 
\end{proof}

\begin{proof}[Proof of Lemma \ref{lem:matrix_ODE}]
The existence and uniqueness of solutions follows from standard linear ODE properties, see for example \cite[Theorem 4.31]{lee_introduction_2018}. Integrate twice and we have
\begin{align}
A(t)
&=t\Ind_n-\int_0^t(t-s)Q(s)A(s)\,ds,
\label{eq:matrix-ode-A}\\
B(t)
&=\Ind_n-\int_0^t(t-s)Q(s)B(s)\,ds.
\label{eq:matrix-ode-B}
\end{align}
Define $M_A(t)=\sup_{0<s\le t}\frac{\vecnormop{A(s)}}{s}$ 
This quantity is finite because $A(0)=0$ and $A'(0)=I_n$,
and hence $A(s)/s\to I_n$ as $s\downarrow0$.

For every $u\in(0,t]$, equation~\eqref{eq:matrix-ode-A} implies
\begin{align*}
\vecnormop{A(u)}
&\le u+\zeta\int_0^u(u-s)\vecnormop{A(s)}ds\\
&\le u+\zeta M_A(t)\int_0^u(u-s)s\,ds\\
&=u+\frac{\zeta u^3}{6}M_A(t).
\end{align*}
Dividing by $u$ and taking the supremum over $u\in(0,t]$,
we obtain
\begin{equation*}
M_A(t)
\le\frac{1}{1-\zeta t^2/6}
\le\frac{24}{23},    
\end{equation*}
and consequently ${\vecnormop{A(t)}\le\frac{24t}{23}}$. Similarly, define $M_B(t)=\sup_{0\le s\le t}\vecnormop{B(s)}$. For every $u\in[0,t]$, equation~\eqref{eq:matrix-ode-B} gives
\begin{align*}
\vecnormop{B(u)}
&\le1+\zeta\int_0^u(u-s)\vecnormop{B(s)}ds\le1+\frac{\zeta u^2}{2}M_B(t).
\end{align*}
Taking the supremum yields
\begin{equation*}
M_B(t)\le1+\frac{\zeta t^2}{2}M_B(t).
\end{equation*}
Thus
\begin{equation*}
\vecnormop{B(t)}
\le M_B(t)
\le\frac{1}{1-\zeta t^2/2}
\le\frac87.
\end{equation*}
By Eq.~\eqref{eq:matrix-ode-A} and $\vecnormop{A(t)}\leq \frac{24t}{23}$, we have 
\begin{align*}
\vecnormop{\frac{A(t)}{t}-\Ind_n}
&\le\frac{\zeta}{t}\int_0^t(t-s)\vecnormop{A(s)}ds\\
&\le\frac{24\zeta}{23t}\int_0^t(t-s)s\,ds=\frac{4\zeta t^2}{23}
\le\frac1{23},
\end{align*}
where the last inequality holds since we assumed $t\leq \frac{1}{2\sqrt{\zeta}}$.  
In particular, $A(t)/t$, and
\begin{equation*}
\vecnormop{\left(\frac{A(t)}{t}\right)^{-1}}
\le
\frac{1}{1-\vecnormop{A(t)/t-\Ind_n}}
\le\frac{23}{22}.
\end{equation*}
This together with $\vecnormop{B(t)}\leq \frac{8}{7}$ implies that 
\begin{equation*}
\vecnormop{tA(t)^{-1}B(t)}
\le\frac{23}{22}\cdot\frac87
<\frac65.
\end{equation*}
For the last inequality, we note that $A'(t)=\Ind_n-\int_0^t Q(u)A(u)du$, which implies 
\begin{equation*}
\begin{aligned}
\vecnormop{A'(t)}&\leq 1+\int_0^t \vecnormop{Q(u)}\vecnormop{A(u)}du\\
&\leq 1+\int_0^t\zeta\cdot\frac{24u}{23}du\leq \frac{26}{23},
\end{aligned}
\end{equation*}
where we inserted our assumption that $t\leq \frac{1}{2\sqrt{\zeta}}$.
\end{proof}

\begin{lemma}\label{lem:tv_dist_approx_smooth}
Let $(\cM,g)$ denote a complete Riemannian manifold and $\pi_1$ and $\pi_2$ are two Borel probability measures defined on $(\cM,g)$. The TV-distance between $\pi_1$ and $\pi_2$ satisfies
\begin{equation*}
    \tvdist{\pi_1}{\pi_2}=\frac12 \sup_{h\in C^\infty_c(\cM):\vecnorm{h}{\infty}\leq 1}\abss{\int_{\cM} h (d\pi_1-d\pi_2)}
\end{equation*}
\end{lemma}

\begin{proof}[Proof of Lemma \ref{lem:tv_dist_approx_smooth}]\label{proof:approx_TV_dist}
Let $\mu$ denotes the signed measure  on $(\cM,g)$ given by $\mu=\pi_1-\pi_2$. According to Hahn decomposition theorem (see for example Theorem 3.3 in \cite{folland_real_1999}) There exists a partition $\cM=\cM_1\sqcup\cM_2$, where $\cM_1$ and $\cM_2$ are Borel sets in $(\cM,g)$, such that
\begin{equation*}
\begin{aligned}
\mu(B)&\geq 0 \text{ for any Borel set }B\subseteq \cM_1,\\
\mu(B)&\leq 0 \text{ for any Borel set }B\subseteq \cM_2.
\end{aligned}
\end{equation*}
For convenience, define $\mu^+ $ and $\mu^-$ be the positive and negative parts of $\mu$ by
\begin{equation*}
    \mu^+(B)\defn\mu(B\cap \cM_1), \quad \mu^-(B)\defn -\mu(B\cap \cM_2),
\end{equation*}
and it is easy to verify that $\mu=\mu^+-\mu^-$. Moreover, $\mu^+$, $\mu^-$ are finite measures on $\cM$ taking values in $[0,\mu(\cM_1)]$ and $[0,\mu(\cM_2)]$ respectively.  

The total variation can be calculated by
\begin{equation}
\tvdist{\pi_1}{\pi_2}\overset{(i)}=\frac12 \sup_{h: \vecnorm{h}{\infty}\leq 1} \abss{\int_{\cM} h (d\pi_1-d\pi_2)}\overset{(ii)}=\frac12\brackets{\mu^+(\cM_1)+\mu^-(\cM_2)} 
\end{equation}
where the supremum in step $(i)$ is taken over all measurable functions $h$, and step $(ii)$ is reached at $h\defn \Ind_{\cM_1}-\Ind_{\cM_2}$.

We note that because $\mu^+$ is a positive finite Borel measure on the Riemannian manifold $(\cM,g)$, thus $\mu^+$ is also regular (see for example Theorem 2.18 in \cite{rudin_real_1987}). For any $\epsilon >0$, there exists two compact sets $K_1\subseteq \cM_1$ and $K_2 \subseteq \cM_2$, such that
\begin{equation}\label{eq:K_i_larger_than}
    \mu^+(K_1)\geq \mu^+(\cM_1)-\epsilon,\quad 
    \mu^-(K_2)\geq \mu^-(\cM_2)-\epsilon. 
\end{equation}
Moreover, since $(\cM,g)$ is locally compact and Hausdorff, and $K_1$, $K_2$ are disjoint compact sets, there exists neighborhoods $U_1,U_2$ satisfying 
\begin{equation*}
K_1\subseteq U_1, K_2\subseteq U_2,\quad U_1\cap U_2 =\varnothing
\end{equation*}
with $U_1$ and $U_2$ having compact closures in $(\cM,g)$. (see Theorem 2.7 in \cite{rudin_real_1987}). As a result, there exists smooth functions $h_i\in C^\infty_c(\cM)$ for $i=1,2$ such that $h_i|_{K_i}\equiv1$, $h_i\in [0,1]$ and $\supp(h_i)\subseteq U_i$, (see for example Proposition 2.25 in \cite{lee_intro_smooth_2012}). 

Let $h=\chi_1-\chi_2$, we note that 
\begin{equation*}
\begin{aligned}
\int_{\cM} h d\pi_1-\int_{\cM} hd\pi_2
&= \int_{\cM_1} (\chi_1-\chi_2) d\mu^+ -\int_{\cM_2} (\chi_1-\chi_2) d\mu^-\\
&\overset{(i)}\geq \int_{K_1} \chi_1 d\mu^+-\mu^+(\cM_1\setminus K_1)+
\int_{K_2} \chi_2 d\mu^--\mu^-(\cM_2\setminus K_2)\\
&\overset{(ii)}= \mu^+(K_1)+\mu^-(K_2)-\mu^+(\cM_1\setminus K_1)-\mu^-(\cM_2\setminus K_2)\\
&\overset{(iii)}\geq \mu^+(\cM_1)+\mu^-(\cM_2)-4\epsilon\\
&=2\tvdist{\pi_1}{\pi_2}-4\epsilon,
\end{aligned}
\end{equation*}
where inequality $(i)$ holds since $\abss{h}\leq 1$ because $\supp(h_1)\cap \supp(h_2)=\varnothing$, inequality $(ii)$ holds since $\chi_i|_{K_i}\equiv 1$, and inequality $(iii)$ holds by Eq.\eqref{eq:K_i_larger_than}. Finally, let $\epsilon\to 0$ and we have proved that the supremum in Eq.\eqref{eq:tv_dist_functional_form} can be restricted to $h\in C^\infty_c(\cM)$ with $\vecnorm{h}{\infty}\leq 1$.

\end{proof}

\section{Lower Bound of Acceptance and Conductance}\label{appendix:acceptance_lower_bound}
In this section, we provide the proof of Lemma \ref{lem:acceptance_lower_bound} as well as the proof of Theorem \ref{th:mixing_under_warm}. By combining Lemma \ref{lem:TV_proposal}, Lemma \ref{lem:acceptance_lower_bound} and Fact \ref{fact:one-step-coupling}, we can easily bound the transition overlap between $\transition_x$ and $\transition_y$ for close $x$ and $y$. This is summarized as Lemma \ref{lem:transition_overlap}, which is furthur used in the proof of Theorem \ref{th:mixing_under_warm}. 

\begin{proof}[Proof of Lemma \ref{lem:acceptance_lower_bound}]
\begin{equation*}
\begin{aligned}
\alpha(x)&=\Exs_{v\sim \Normal(0,\frac{r^2}{n}\Ind_n)}\min\braces{1,{e^{-f(\exp_x(v))+f(x)}}}\\
&\overset{(i)}\geq \Exs_{v\sim \Normal(0,\frac{r^2}{n}\Ind_n)}\min\braces{1,{e^{-\angles{v,\gradf(x)}-\frac{L}{2}\vecnorm{v}x^2}}}\\
&\overset{(ii)}\geq \Exs_{v\sim \Normal(0,\frac{r^2}{n}\Ind_n)}\brackets{\Ind_{\braces{\angles{v,\gradf(x)}\leq 0}}\cdot{e^{-\frac{L}{2}\vecnorm{v}x^2}}}\\
&\overset{(iii)}\geq \frac12\times  \Exs_{v\sim \Normal(0,\frac{r^2}{n}\Ind_n)}\brackets{e^{-\frac{L}{2}\vecnorm{v}x^2}}\\
&=\frac12 \parenth{\frac{Lr^2}{n}+1}^{-n/2}\geq \frac12 \exp\parenth{-\frac{Lr^2}{2}}\geq 0.44
\end{aligned}
\end{equation*}
where inequality $(i)$ holds by $L$-smoothness as in Assumption \ref{assump:density_regularity}, inequality $(ii)$ holds by restricting to those $v$ such that $\angles{v,\nabla f(x)}\leq 0$, and inequality $(iii)$ holds by symmetry of the Gaussian distributions. The last inequality follows from our assumption $\sqrt{L}r\leq \frac{1}{10}$. 

\end{proof}

\begin{lemma}\label{lem:transition_overlap}
Assume we set the step-size $r>0$ such that $\sqrt{\Upsilon} r\leq \frac{1}{10}$ in Algorithm \ref{algo_geodesic_walk}. Pick any $x,y\in \cM$ such that $d(x,y)\leq \frac{r}{25\sqrt{n}}$, and the total variation distance between $\transition_x$ and $\transition_y$ defined in Eq.\eqref{eq:transition_def} satisfies:
\begin{equation*}
\tvdist{\transition_x}{\transition_y}\leq \frac{7}{10}
\end{equation*}
\end{lemma}

\begin{proof}[Proof of Lemma \ref{lem:transition_overlap}]
Since our choice of $r$ satisfies $ \sqrt{L}r\leq \frac{1}{10}$, Lemma \ref{lem:acceptance_lower_bound} implies that the acceptance rate at any $x\in\cM$ satisfies
\begin{equation*}
    \alpha(x)\defn \Exs_{Z\sim \proposal_x}\brackets{\alpha(x,Z)}\geq 0.44
\end{equation*}
with $\alpha(x,z)\defn \min\braces{1,\frac{e^{-f(z)}}{e^{-f(x)}}}$. As a result, Fact \ref{fact:one-step-coupling} implies that 
\begin{equation*}
\begin{aligned}
\tvdist{\transition_x}{\transition_y}&\leq \tvdist{\proposal_x}{\proposal_y}+1-0.44\\
&\leq \frac{1}{10}+1-0.44\leq \frac{7}{10},
\end{aligned}
\end{equation*}
where we applied Lemma \ref{lem:TV_proposal} due to our choice of $r$ and the distance $d(x,y)\leq \frac{r}{25\sqrt{n}}$. 

\end{proof}

\begin{proof}[Proof of Theorem \ref{th:mixing_under_warm}]
For any partition $\cM=A_1\sqcup A_2$ such that $A_1,A_2$ are measurable. We show the following inequality
\begin{equation}\label{eq:ergodic_flow}
\int_{A_1}\transition_x(A_2)\pi(dx)\geq \min\braces{\frac{1}{20},\frac{\isop r}{1000\sqrt{n}}}\min\braces{\pi(A_1),\pi(A_2)}.
\end{equation}
We define two bad-conductance subsets of $A_1$ and $A_2$ by 
\begin{equation*}
A_1'\defn  \braces{x\in A_1|\transition_x(A_2)\leq \frac{1}{10}},\quad 
A_2'\defn  \braces{x\in A_2|\transition_x(A_1)\leq \frac1{10}},
\end{equation*}

If $\pi(A_1')\leq \frac12\pi(A_1)$ or $\pi(A_2')\leq \frac12\pi(A_2)$, we assume $\pi(A_1')\leq \frac12 \pi(A_1)$ without loss of generality since $\int_{A_1}\transition_x(A_2)\pi(dx)=\int_{A_2}\transition_x(A_1)\pi(dx)$. Then 
\begin{equation*}
\int_{A_1}\transition_x(A_2)\pi(dx)\geq \int_{A_1\setminus A_1'}\transition_x(A_2)\pi(dx)\geq \frac{\pi(A_1\setminus A_1')}{10}\geq \frac{\pi(A_1)}{20}\geq \frac{1}{20}\min\braces{\pi(A_1),\pi(A_2)},
\end{equation*}
and Eq.\eqref{eq:ergodic_flow} is proved in this case. If $\pi(A_1')>\frac12 \pi(A_1)$ and $\pi(A_2')>\frac12\pi(A_2)$, we have for any $x\in A_1'$ and any $y\in A_2'$,
\begin{equation*}
\begin{aligned}
\tvdist{\transition_x}{\transition_y}&\geq{\transition_x(A_1)-\transition_y(A_1)}= 1-\transition_x(A_2)-\transition_y(A_1)\geq 1-\frac1{10}-\frac1{10},
\end{aligned}
\end{equation*}
thus by Lemma \ref{lem:transition_overlap}, we have $d(x,y)>\frac{r}{25\sqrt{n}}$, which implies $d(A_1',A_2')\geq\frac{r}{25\sqrt{n}}$. 

By our assumption of isoperimetry of $\pi$  and Fact \ref{fact:3_set_isop}, we have
\begin{equation}\label{eq:conduct_component1}
\begin{aligned}
\pi(\cM \setminus (A_1'\sqcup A_2'))&\geq \isop\cdot d(A_1',A_2')\cdot \min\braces{\pi(A_1'),\pi(A_2')}\\
&\geq \isop \cdot \frac{r}{25\sqrt{n}} \cdot\frac12 \min\braces{\pi(A_1),\pi(A_2)},
\end{aligned}
\end{equation}
where in the second inequality we used $\pi(A_i')>\frac12\pi(A_i)$ for $i=1,2$.  Moreover, we have
\begin{equation}\label{eq:conduct_component2}
\begin{aligned}
\int_{A_1}\transition_x(A_2)\pi(dx)&=\frac12\int_{A_1}\transition_x(A_2)\pi(dx)+
\frac12\int_{A_2}\transition_x(A_1)\pi(dx)\\
&\geq \frac12 \int_{A_1\setminus A_1'}\frac{\pi(dx)}{10}+\frac12 \int_{A_2\setminus A_2'}\frac{\pi(dx)}{10}=\frac{1}{20}\pi(\cM \setminus (A_1'\sqcup A_2')).
\end{aligned}
\end{equation}
Combining Eq.\eqref{eq:conduct_component1} and Eq.\eqref{eq:conduct_component2}, Eq.\eqref{eq:ergodic_flow} is proved. As a result, the conductance $\Phi$ of $\transition$ is lower bounded by
\begin{equation*}
    \Phi\geq \min\braces{\frac1{20},\frac{\psi\cdot r}{1000\sqrt{n}}}
\end{equation*}
Since conductance $\tilPhi$ for the lazified transition kernel $\widetilde\cT$ is at least $\frac12 \Phi$, where $\Phi$ is the conductance for the transition kernel $\transition$ in Eq.\eqref{eq:transition_def} , thus by Eq.~\eqref{eq_Lovas}, we have
\begin{equation*}
\tvdist{\widetilde{\cT}^N(\mu_0)}{\pi}\leq \sqrt{M}\parenth{1-\frac12\widetilde\Phi^2}^N\leq  \sqrt{M}\exp\parenth{-\frac{N}{8}\Phi^2}.
\end{equation*}
To ensure $\tvdist{\widetilde{\cT}^N(\mu_0)}{\pi}<\epsilon$, it is adequate to require $\sqrt{M}\exp\parenth{-\frac{N}{8}\Phi^2}<\epsilon$, which translates to
\begin{equation*}
    N\geq \frac{8}{\Phi^2}\ln\parenth{\frac{\sqrt{M}}{\epsilon}}.
\end{equation*}
By the lower bound of $\Phi$, $N$ chosen in Eq.\eqref{eq:inputs_choice} satisfies the requirement. 

\end{proof}

\section{Proofs for Specific Distributions on Manifolds}\label{appendix:specific_distri_proof}

In this section, we provide computations for smoothness parameters $L,K,G$ and isoperimetric constant $\psi$ for various distributions on specific manifolds, so that Theorem \ref{th:mixing_under_warm} can be applied to specific distributions on manifolds.

\begin{proof}[Proof of Corollary \ref{cor:uniform_positively_manifolds}]
Let $\braces{e_i}_{i=1}^n$ be an orthonormal basis for $T_x\cM$. By definition of Ricci curvatures, 
\begin{equation*}
\begin{aligned}
\Ric_x(u,u)&=\trace\parenth{Z\mapsto R(Z,u)u}=\sum_{i=1}^n \angles{R(e_i,u)u,e_i}_x\\
&\geq \sum_{i=1}^n k\parenth{\angles{u,u}_x\angles{e_i,e_i}_x-\angles{u,e_i}_x^2}\\
&=(n-1)k\angles{u,u}_x.
\end{aligned}
\end{equation*}
So the Ricci curvature tensor satisfies $\Ric\succeq (n-1)k g$. Since we have $f\equiv 0$ for uniform distributions, thus $L=0$ and the curvature-dimension condition in Fact \ref{fact:curvature_dim_cond} is satisfied with $\rho={(n-1)k}$. The isoperimetry $\psi$ in Theorem \ref{th:mixing_under_warm} is thus $\psi\geq \sqrt{2(n-1)k/\pi}$. Inserting the bound $K,G$ as well, Corollary \ref{cor:uniform_positively_manifolds} is then implied by Theorem \ref{th:mixing_under_warm}, where the bound for $N$ holds since $\frac{\pi n}{2(n-1)}\leq \pi$ for any $n\geq 2$. 

\end{proof}

\begin{proof}[Proof of Corollary \ref{cor:bingham_sphere}]
For $n\geq 3$, it is well-known that the sphere $S^{n-1}$ as a Riemannian submanifold of $\real^{n}$ has constant sectional curvature $1$, thus the Riemann curvature tensor $R:\mathfrak{X}(S^{n-1})^3\to \mathfrak{X}(S^{n-1})$ has property 
\begin{equation}\label{eq:R_tensor_constant_sec}
    R(X,Y)Z=\angles{Y,Z}X-\angles{X,Z}Y,
\end{equation}
see \cite[Proposition 8.36]{lee_introduction_2018}. From Eq.\eqref{eq:R_tensor_constant_sec}, we can easily deduce that 
\begin{equation*}
\vecnormop{R}\leq 1\text{ and }\nabla R\equiv 0,
\end{equation*}
where $\nabla R$ is the covariant derivative of $R$ defined in Eq.\ref{eq:cov_deri_R}. 
Let
\begin{equation*}
f(x)\defn -x\tp Ax-b\tp x. 
\end{equation*}
For a Riemannian submanifold of Euclidean space, the gradient of $f$ can be calculated by projecting the its Euclidean gradient onto $T_x\cM$, see \cite[Proposition 3.61]{boumal_introduction_2023}. Fix a point $x\in S^{n-1}$, the $\nabla f(x)\in T_x S^{n-1}$ can be calculated by 
\begin{equation*}
\nabla f(x)= \Proj_x\parenth{Df(x)}=(\Ind_{n}-xx\tp) \parenth{-2Ax-b}.
\end{equation*}
Similarly, the Hessian of $f$ can be calculated by first extending $\nabla f$ to a neighborhood of $S^{n-1}$, then taking derivative in the Euclidean space and projecting back to $T_x S^{n-1}$, see  \cite[Theorem 5.2]{boumal_introduction_2023} for details. As a result, $\Hess f:T_x S^{n-1}\to T_x S^{n-1}$ follows 
\begin{equation*}
\Hess f(x)[u]=-2Au+2(x\tp Au)x + 2(x\tp Ax)u+(x\tp b) u.
\end{equation*}
 Thus for any $w\in T_x S^{n-1}$,
\begin{equation*}
\begin{aligned}
\angles{\Hess f(x)[u],w}_x&=\angles{-2Au+2(x\tp A u) x +2(x\tp Ax)u+(x\tp b)u,w}_x\\
&= -2w\tp A u +2(x\tp A x) w\tp u +(x\tp b)w\tp u,
\end{aligned}
\end{equation*}
where the last equation follows from $u\in T_x S^{n-1}$ thus $u\tp x=0$. So we have
\begin{equation*}
\vecnorm{\Hess f(x)[u]}{}\leq \enorm{-2Au+2(x\tp Ax)u+(x\tp b)u},
\end{equation*}
thus the Hessian satisfies
\begin{equation*}
\vecnormop{\Hess f(x)}\leq 2\eigenmax(A)-2\eigenmin(A)+\enorm{b}=\Delta. 
\end{equation*}
Moreover, the Ricci curvature tensor on unit sphere $S^{n-1}$ is 
\begin{equation*}
\Ric=(n-2)g,
\end{equation*}
the reader can check \cite[Proposition 8.36]{lee_introduction_2018}, thus for any $u\in T_x S^{n-1}$ we have
\begin{equation*}
\begin{aligned}
(\Hess f +\Ric) (u,u)&= \angles{\Hess f(x)[u],u}_x+ (n-2)\angles{u,u}_x\\
&=u\tp\parenth{-2A+(2x\tp Ax+x\tp b+n-2)\Ind_{n}}u.
\end{aligned}
\end{equation*}
As a result, we have
\begin{equation*}
\Hess f+\Ric\succeq \braces{2\eigenmin(A)-2\eigenmax(A)-\enorm{b}+(n-2)}g, 
\end{equation*}
thus curvature-dimension condition (Fact \ref{fact:curvature_dim_cond}) implies the isoperimetry defined in Assumption~\ref{assump:isop} satisfies $\psi\geq \sqrt{2\parenth{-\Delta+n-2}/\pi}$. 
We also insert the bound $L=\Delta$, $K=G=1$, then Theorem \ref{th:mixing_under_warm} implies this corollary. 
\end{proof}

\begin{lemma}[Isoperimetry for BMF Distributions on Spheres]\label{lem:isop_BMF_spheres_uniform}
The isoperimetric constant defined in Assumption \ref{assump:isop} for the BMF distribution on spheres $S^{n-1}$ for $n\geq3$, 
\begin{equation*}
d\pi(x)\propto \exp\parenth{x\tp Ax+b\tp x}d\vol_g(x)    
\end{equation*}
satisfies
\begin{equation*}
\psi\geq \frac{2}{\pi} \sqrt{n-1} \exp\parenth{ -\eigenmax(A)+\eigenmin(A)-2\enorm{b}}.
\end{equation*}
\end{lemma}

\begin{proof}

We first introduce the \textit{isoperimetric profile} $I_\pi:(0,1)\to\real$ for a probability distribution $\pi$ defined on $(\cM,g)$,
\begin{equation}\label{eq:isop_profile_def}
I_\pi(t)=\inf_{A\,\mathrm{ Borel},\pi(A)=t}\pi^+ (A)
\end{equation}
It is known that (see for example \cite{bogelein_quantitative_2017}) the isoperimetric profile $I_{S^{n-1}}(\cdot)$ for uniform distributions of spheres is
\begin{equation}\label{eq:isop_profile_unif_sphere}
I_{S^{n-1}}(t)=\frac{\Gamma(\frac{n}{2})}{\sqrt{\pi}\Gamma(\frac{n-1}{2})}
\sin^{n-2}(F_n^{-1}(t)),
\end{equation}
where $F_n(\theta)=\frac{\int_0^\theta \sin^{n-2}(s)ds}{\int_0^\pi \sin^{n-2}(s)ds}$, with the infimum in Eq.\eqref{eq:isop_profile_def} achieved for spherical caps.  It is easy to verify that for $\theta\in [0,\frac{\pi}{2}]$, 
\begin{equation*}
F_n(\theta)\leq \frac12 \sin^{n-2}(\theta).
\end{equation*}
Thus for $t\in (0,\frac12]$, set $\theta\defn F_n^{-1}(t)$, and we have
\begin{equation*}
    I_{S^{n-1}}(t)= \frac{\Gamma(\frac{n}{2})}{\sqrt{\pi}\Gamma(\frac{n-1}{2})}\sin^{n-2}(\theta)\geq \frac{\Gamma(\frac{n}{2})}{\sqrt{\pi}\Gamma(\frac{n-1}{2})}2F_n(\theta)=\frac{2\Gamma(\frac{n}{2})}{\sqrt{\pi}\Gamma(\frac{n-1}{2})} t,
\end{equation*}
since $t\in (\frac12,1)$, Eq.\eqref{eq:isop_profile_unif_sphere}, we can easily verify that $F_n^{-1}(t)=\pi-F_n^{-1}(1-t)$. So we have
\begin{equation*}
 I_{S^{n-1}}(t)= \frac{\Gamma(\frac{n}{2})}{\sqrt{\pi}\Gamma(\frac{n-1}{2})}\sin^{n-2}(F_n^{-1}(t))=\frac{\Gamma(\frac{n}{2})}{\sqrt{\pi}\Gamma(\frac{n-1}{2})}\sin^{n-2}(F_n^{-1}(1-t))=I_{S^{n-1}}(1-t).
\end{equation*}
As a result, for any $t\in (0,1)$, we have
\begin{equation*}
    I_{S^{n-1}}(t)\geq 2\frac{\Gamma(\frac{n}{2})}{\sqrt{\pi}\Gamma(\frac{n-1}{2})} \min\braces{t,1-t}.
\end{equation*}
For Bingham-von Mises-Fisher distribution on sphere with symmetric $A\in\real^{n\times n}$ and $b\in\real^n$, the target density with respect to the uniform measure $d\vol_g$ on $S^{n-1}$ satisfies
\begin{equation*}
    \frac{d\pi}{d\vol_g}(x)=\cZ^{-1} e^{x\tp Ax+b\tp x},
\end{equation*}
where $\cZ\defn\int \exp(x\tp Ax+b\tp x) d\vol_g(x)$ is the normalizing constant, thus it satisfies
\begin{equation*}
    \cZ^{-1} e^{\eigenmin(A)-\enorm{b}}\leq \frac{d\pi}{d\vol_g}(x)\leq \cZ^{-1} e^{\eigenmax(A)+\enorm{b}}.
\end{equation*}
The isoperimetric profile of the BMF distribution on spheres can be lower bounded by bounded changes of measures, see \cite[Proposition 28]{andrieu_explicit_2024}, which was motivated by log-sobolev inequalities under bounded change of measure in \cite{holley_logarithmic_1987,milman_properties_2012}. So we have
\begin{equation*}
\begin{aligned}
I_{\mathrm{BMF}}(t)&\geq e^{\eigenmin(A)-\eigenmax(A)-2\enorm{b}} I_{S^{n-1}}(t)\\
&\geq 2\frac{\Gamma(\frac{n}{2})} {\sqrt{\pi}\Gamma(\frac{n-1}{2})} e^{\eigenmin(A)-\eigenmax(A)-2\enorm{b}}\min\braces{t,1-t}\\
&\geq \frac{2}{\pi} \sqrt{n-1} e^{-\Delta(A)-2\enorm{b}}\min\braces{t,1-t},
\end{aligned}
\end{equation*}
where $\Delta(A)\defn \eigenmax(A)-\eigenmin(A)$, and the last inequality follows $\frac{\Gamma({n}/{2})}{\Gamma(\parenth{n-1}/{2})}\geq \sqrt{\frac{n-1}{\pi}}$ for $n\geq 3$.     
\end{proof}

\begin{lemma}\label{lem:curv_bound_stiefel}
Let $\St(n,p)$ denote the Stiefel manifold endowed with Euclidean metric on $\real^{n\times p}$ then for $x\in \St(n,p)$, the Riemann curvature tensors at $x$ can be bounded by 
\begin{equation*}
\vecnormop{R}\leq 2,\quad \vecnormop{\nabla R}\leq 8.
\end{equation*}
\end{lemma}

\begin{proof}[Proof of Lemma \ref{lem:curv_bound_stiefel}]
It is well-known that for $U,V,W\in T_X\St(n,p)$ we have
\begin{equation}\label{eq:R_tensor_Stiefel}
R(U,W)V=\Proj_X\braces{U\Sym(W\tp V)-W\Sym(U\tp V)},
\end{equation}
where $\Proj_X$ denotes the projection from $\real^{n\times p}$ to the tangent space at $X$, and $\Sym$ is the symmetrization operator
$\Sym(Y)\defn\frac12\parenth{Y+Y\tp}$. It is obvious that,
\begin{equation*}
    \vecnormF{R(U,W)V}\leq 2\vecnormF{W}\vecnormF{U}\vecnormF{V},
\end{equation*}
where $\vecnormF{\cdot}$ denote the Frobenius norm of matrices in $\real^{n\times p}$, so we have $\vecnormop{R}\leq 2$ at any point in $\St(n,p)$. To bound $\vecnormop{\nabla R}$, we note that by definition 
\begin{equation*}
(\nabla _Z R) (U,W)V \defn \nabla_Z\parenth{R(U,W)V}-
R(\nabla_ZU,W)V-R(U,\nabla_ZW)V-R(U,W)(\nabla_ZV),
\end{equation*}
Fix $X$ and $Z$, since $\nabla_Z R$ has the tensor property, $(\nabla_ZR)(\cdot,\cdot)\cdot$ only depends on $U,V,W$ via their values at $X$. So without loss of generality, we may assume $\nabla_ZU=\nabla_ZV=\nabla_ZW=0$ at $X$. Thus at $X$, we have
\begin{equation}\label{eq:nabla_Z_R_equals}
(\nabla_Z R)(U,W)V=\nabla_Z(R(U,W)V).
\end{equation}
Moreover, let $\barU,\barV,\barW$ denotes the extensions of vector fields $U,V,W$ to $\real^{n\times p}$, then we have
\begin{equation}\label{eq:nabla_Z_U}
\begin{aligned}
    0&=\nabla_Z U=\Proj_X D_Z\barU\\
    &=D_Z\barU-X\Sym(\parenth{D_Z\barU}\tp X),
\end{aligned}
\end{equation}
where the last equation can be found in Eq (7.28) from \cite{boumal_introduction_2023}, also by the property $U\in T_X\St(n,p)$, 
\begin{equation*}
X\tp U+U\tp X=0. 
\end{equation*}
Taking derivatives on both sides, we have
\begin{equation*}
X\tp D_Z\barU + (D_Z\barU)\tp X+Z\tp U+U\tp Z=0,
\end{equation*}
inserting this to Eq.\eqref{eq:nabla_Z_U}, we have
\begin{equation*}
    D_Z\barU=-X\Sym(Z\tp U), 
\end{equation*}
which further implies that at $X$, we have
\begin{equation}\label{eq:D_Z_U_bound}
\begin{aligned}
\vecnormF{D_Z\barU}&=\trace\parenth{D_Z\barU\tp D_Z\barU}^{\frac12}\\
&=\trace\parenth{\Sym(Z\tp U)\tp X\tp X \Sym(Z\tp U) }^{\frac12}\\
&\overset{(i)}=\trace\parenth{\Sym(Z\tp U)\tp \Sym(Z\tp U) }^{\frac12}\leq \vecnormF{U}\vecnormF{Z},
\end{aligned}
\end{equation}
where equation $(i)$ holds since $X\tp X=\Ind_p$ for the Stiefel manifolds. Similarly, the above bound also holds for $\barV,\barW$. Moreover, we note that $\angles{R(U,W)V,Y}$ only depends on $U,W,V,Y$ via their values at $X$, thus we may assume $\nabla_Z Y=0$ at $X$ as well.  
\begin{equation*}
\begin{aligned}
\angles{R(U,W)V,Y}&=\angles{\Proj_X\braces{U\Sym(W\tp V)-W\Sym(U\tp V)},Y}_X\\
&\overset{(i)}=\angles{\barU\Sym(\barW\tp \barV)-\barW\Sym(\barU\tp \barV),\barY}_{\real^{n\times p}}
\end{aligned}
\end{equation*}
where equation $(i)$ holds since $\Proj_X$ is self-adjoint and $Y\in T_X\St(n,p)$. Let $F$ denotes the multilinear form $F:(\real^{n\times p})^4\to\real$ given by 
\begin{equation*}
    F(\barU,\barW,\barV,\barY)\defn \angles{\barU\Sym(\barW\tp \barV)-\barW\Sym(\barU\tp \barV),\barY}_{\real^{n\times p}}.
\end{equation*}
It is easy to see that $F$ is linear in each of its argument, thus we have
\begin{equation}\label{eq:bound_Z_R}
\begin{aligned}
\abss{Z\angles{R(U,W)V,Y}}&=\abss{Z \braces{F(\barU,\barW,\barV,\barY)}}\\
&=\big|F(D_Z\barU,\barW,\barV)\barY +F(\barU,D_Z\barW,\barV)\barY+\\
&\quad F(\barU,\barW,D_Z\barV)\barY+F(\barU,\barW,\barV)D_Z\barY\big|\\
&\leq 8\vecnormF{U}\vecnormF{W}\vecnormF{V}
\vecnormF{Y}\vecnormF{Z},
\end{aligned}
\end{equation}
where the last equation holds by inserting  $\vecnormop{F}\leq 2$ and the bounds in Eq.\eqref{eq:D_Z_U_bound}. We also note that 
\begin{equation*}
\begin{aligned}
\abss{\angles{\nabla_Z \parenth{R(U,W)V},Y}}&=\abss{Z\angles{R(U,W)V,Y}-\angles{R(U,W)V,\nabla_ZY}}\\
&\overset{(i)}= \abss{Z\angles{R(U,W)V,Y}}\\
&\leq 8\vecnormF{U}\vecnormF{W}\vecnormF{V}
\vecnormF{Y}\vecnormF{Z},
\end{aligned}
\end{equation*}
where equation $(i)$ holds by the assumption $\nabla_ZY=0$, and the last inequality holds by Eq.\eqref{eq:bound_Z_R}. Using Eq.\eqref{eq:nabla_Z_R_equals}, we have 
\begin{equation*}
\begin{aligned}
\vecnormF{(\nabla_ZR)(U,W)V}&=\vecnormF{\nabla_Z\parenth{R(U,W)V}}\\
&=\max_{Y\in T_X\St(n,p),\vecnormF{Y}=1} \abss{\angles{\nabla_Z \parenth{R(U,W)V},Y}}\\
&\leq 8\vecnormF{U}\vecnormF{W}\vecnormF{V}\vecnormF{Z},
\end{aligned}
\end{equation*}
thus we conclude that $\vecnormop{\nabla R}\leq 8$. 
\end{proof}

\begin{proof}[Proof of Corollary \ref{cor:bingham_Stiefel}]

According to the bounds of $\vecnormop{R}$ and $\vecnormop{\nabla R}$ in Lemma \ref{lem:curv_bound_stiefel}, we set $K=2$ and $G=8$ in Theorem \ref{th:mixing_under_warm}. Let $f(X)=-\trace\parenth{C\tp X +BX\tp AX}$, following the steps for computing the gradients/Hessians on a Riemannian submanifolds of Euclidean space (Check \cite[Proposition 3.61 \&Theorem 5.2]{boumal_introduction_2023}), we have
\begin{equation}\label{eq:grad_Hess_f_Stiefel}
\begin{aligned}
&\nabla f(X)= -\Proj_X\parenth{C+2AXB}\\
&\Hess f(X)[U]=\Proj_X\parenth{-2AUB+US_X},
\end{aligned}
\end{equation}
where $U\in T_X \St(n,p)$, $\Proj_X$ denotes the projection from $\real^{n\times p}$ to the tangent space $T_X\St(n,p)$, and $S_X\in \real^{p\times p}$ denotes the matrix defiend by 
\begin{equation*}
S_X\defn \Sym(X\tp C)+X\tp A XB +BX\tp AX.
\end{equation*}
We note that the Hessian computed in Eq.\eqref{eq:grad_Hess_f_Stiefel} remains the same if we change $A$ to $A+\delta \Ind_{n}$, so we can assume that $\vecnormop{A}\leq \frac12 \parenth{\eigenmax(A)-\eigenmin(A)}$. We also note that $\abss{\angles{H,D}}\leq \vecnormop{D}\trace\parenth{H}$ for square matrices $H,D$ and $H=H\tp \succeq 0$. So for any $U\in T_X\St(n,p)$, 
\begin{equation}\label{eq:Stiefel_Hessian_lower_bound}
\begin{aligned}
\angles{\Hess f(X)[U],U}&=\angles{\Proj_X\parenth{-2AUB+US_X},U}\\
&=\trace\parenth{-2U\tp AUB+U\tp US_X}\\
&\overset{(i)}\geq-2\vecnormop{A}\vecnormop{B}\vecnormF{U}^2-\vecnormop{S_X}\trace\parenth{U\tp U}\\
&\overset{(ii)}\geq -2\vecnormop{A}\vecnormop{B}\vecnormF{U}^2-\parenth{\vecnormop{C}+2\vecnormop{A}\vecnormop{B}}\vecnormF{U}^2\\
&\geq -\braces{2\parenth{\eigenmax(A)-\eigenmin(A)}\vecnormop{B}+\vecnormop{C}}\vecnormF{U}^2. 
\end{aligned}
\end{equation}
where inequality $(i)$ holds since $\vecnormF{HD}\leq \vecnormop{H}\vecnormF{D}$ for any compatible matrices $H$ and $D$, and equation $(ii)$ holds by noticing $\vecnormop{X}=\vecnormop{X\tp}=1$.  
Moreover, by the Riemannian curvauture tensor in Eq.\eqref{eq:R_tensor_Stiefel}, the Ricci curvature tensor of $\St(n,p)$ is computed to be (we omit the procedures here)
\begin{equation*}
\Ric_X(U,V)=(n-p-1)\angles{U,V}_\mathrm{F}+\frac{p+2}{4}
\angles{X\tp U,X\tp V}_\mathrm{F},
\end{equation*}
thus the curvature dimension condition in Fact \ref{fact:curvature_dim_cond} is bounded by 
\begin{equation*}
\begin{aligned}
\angles{\Hess f(X)[U],U}+\Ric_X(U,U)\geq \parenth{n-p-1-\Delta}\angles{U,U}.
\end{aligned}
\end{equation*}
As a result of Fact \ref{fact:curvature_dim_cond}, the isoperimetric constant $\psi$ satisfies $\psi\geq \parenth{\frac{2}{\pi}(n-p-1-\Delta)}^{1/2}$. Following the same procedure as Eq.\eqref{eq:Stiefel_Hessian_lower_bound}, we have 
\begin{equation*}
\angles{\Hess f(X)[U],U}\leq \Delta \vecnormF{U}^2,
\end{equation*}
inserting $K=2,G=8,L=\Delta$ as well as $\psi$, the Theorem \ref{th:mixing_under_warm} implies Corollary \ref{cor:bingham_Stiefel}.  

\end{proof}

\end{document}